\documentclass[preprint,prd,aps,preprintnumbers,showpacs, nofootinbib,superscriptaddress]{revtex4-1}
\usepackage[T1]{fontenc}
\usepackage{amsmath}
\usepackage{graphicx}
\usepackage{hyperref}

\begin{document}
\title{Survey of Intermediate Matter Domination: Complementarity between Gravitational Wave and Laboratory Searches}

\author{Wei Liu}
\email{wei.liu@njust.edu.cn}
\affiliation{Department of Applied Physics and MIIT Key Laboratory of Semiconductor Microstructure and Quantum Sensing, Nanjing University of Science and Technology, Nanjing 210094, China}

\author{Anish Ghoshal}
\email{a.ghoshal@sussex.ac.uk}
\affiliation{Department of Physics and Astronomy, University of Sussex, Brighton BN1 9RH, United Kingdom}

\author{Frank F. Deppisch}
\email{f.deppisch@ucl.ac.uk}
\affiliation{Department of Physics and Astronomy, University College London, Gower Street, London WC1E 6BT, United Kingdom}

\begin{abstract}
We study how thermally produced long-lived particles (LLPs) can generate an intermediate matter-dominated (IMD) era before Big Bang Nucleosynthesis and thereby suppress the inflationary gravitational-wave (GW) background. Relative to earlier studies, this work has four main ingredients: we formulate a generic decay-width framework for LLP-induced IMD, map the resulting entropy injection to detector-level GW observables, benchmark the generic description against exact decay widths in concrete models, and quantify complementarity with laboratory LLP searches. We show how the onset, depth, and width of the GW suppression are controlled by the LLP mass, lifetime, and dilution factor. We then apply this framework to a gauged $Z^\prime$, heavy neutral leptons and a singlet scalar, and assess observability with GW detectors such as LISA, THEIA, $\mu$ARES and DECIGO. We find significant complementarity with laboratory searches in DUNE, SHiP and MATHUSLA. The existence of a suppression feature in the GW spectrum and its scaling with mass and decay width are model independent, whereas the detailed mapping to particle couplings depends on decay thresholds, thermalization, branching fractions and the assumed inflationary spectrum.
\end{abstract} 
\maketitle

\section{Introduction}

Primordial gravitational waves (GWs) provide a rare and direct probe of the pre-BBN Universe. Once generated during inflation, tensor modes propagate through the subsequent cosmic history and retain a memory of any departure from the standard radiation-dominated evolution \cite{Caprini:2018mtu, Bin_truy_2012, Roshan2024, van_Remortel_2023, Christensen_2018, Caprini_2016, Caldwell:2018giq, Boyle:2005se, Barman:2023ktz}. This makes the inflationary GW background an especially promising probe of non-standard eras that would otherwise be inaccessible to conventional cosmological observables \cite{Pearce_2024, BARENBOIM2016430, Assadullahi_2009, Alabidi_2013, Kohri_2018, Inomata_2019, Seto:2003kc, Boyle:2007zx, Kuroyanagi:2008ye, Nakayama:2009ce, Kuroyanagi:2013ns, Jinno:2013xqa, Saikawa:2018rcs, Chen:2024roo}. The observational case for studying primordial GW backgrounds has strengthened considerably in recent years. Ground-based interferometers have established GW astronomy through compact-binary detections \cite{LIGOScientific:2016aoc, LIGOScientific:2016sjg, LIGOScientific:2017bnn, LIGOScientific:2017vox, LIGOScientific:2017ycc, LIGOScientific:2017vwq} while pulsar-timing array collaborations have reported evidence for a stochastic signal at nano-Hertz frequencies \cite{NANOGrav:2023gor, NANOGrav:2023hvm, EPTA:2023fyk, Reardon:2023gzh, Xu:2023wog, Miles:2024seg}. Motivated by these developments, a broad program now exists to test primordial GW signals with current and future facilities across many frequency bands \cite{Badurina:2021rgt, Graham:2016plp, Graham:2017pmn, Badurina:2019hst, Punturo:2010zz, Hild:2010id, LIGOScientific:2016wof, Reitze:2019iox, Baker:2019nia, AEDGE:2019nxb, Sesana:2019vho, Garcia-Bellido:2021zgu, NANOGRAV:2018hou, Aggarwal:2018mgp, NANOGrav:2020bcs, Carilli:2004nx, Janssen:2014dka, Weltman:2018zrl, EPTA:2015qep, EPTA:2015gke}.

In this paper, we focus on an intermediate matter-dominated (IMD) era generated by a thermally produced long-lived particle (LLP). Once such a particle becomes non-relativistic, its energy density redshifts more slowly than radiation and can temporarily dominate the expansion of the Universe. Its eventual out-of-equilibrium decay injects entropy, restores radiation domination and leaves a characteristic suppression in the inflationary GW spectrum \cite{Nakayama:2008ip, Nakayama:2008wy, Kuroyanagi:2011fy, Buchmuller:2013lra, Buchmuller:2013dja, Jinno:2014qka, Kuroyanagi:2014qza, Bernal:2020ywq, Ghoshal:2023sfa, Ghoshal:2022ruy, Berbig:2023yyy, Borboruah:2024eha, Borboruah:2024eal, Ghoshal:2024gai}. The basic observable logic is simple: the frequency at which the spectrum first departs from the standard result traces the timing of the IMD transition, while the depth and width of the suppression encode the LLP lifetime and the accompanying entropy release \cite{Datta:2022tab, Datta:2023vbs, Chianese:2024nyw, Datta:2025yow, Borboruah:2025hai, Cheek:2025gvx, Spalding:2026pmp, Ghoshal:2026ros}. LLPs are well motivated in many extensions of the Standard Model, and dedicated laboratory efforts such as MATHUSLA, DUNE, FASER, PS191 and SHiP are actively targeting them \cite{Gonzalez_Suarez_2021, jeanty2025longlivedparticlestheoryexperimental,  Lee_2019, Alimena_2020, Verhaaren, Okada:2026evy, Feng:2017vli, FASER:2018eoc, FASER:2018bac, FASER:2019aik, DUNE:2015lol, Berryman:2019dme, Batell:2020vqn, Curtin:2018mvb, Bernardi:1985ny, Gorbunov:2021ccu, SHiP:2015vad}. This raises a natural and timely question: To what extent can a primordial GW measurement provide information that is complementary to, or independent from, laboratory LLP searches? Our answer is that GW observables are particularly sensitive to the cosmological lifetime of an LLP and can therefore probe extremely small couplings that are difficult to access in terrestrial experiments. Such an idea was preliminarily sketched in \cite{Ghoshal:2026ros}; here we study this in detail with concrete predictions.

It is useful to state precisely how the present analysis goes beyond earlier work, including our own. Refs.~\cite{Berbig:2023yyy, Borboruah:2024eha, Datta:2022tab, Datta:2023vbs, Chianese:2024nyw} used the IMD imprint on the inflationary GW spectrum as a tomographic probe of seesaw and leptogenesis scenarios, Ref.~\cite{Borboruah:2025hai} connected such imprints to laboratory searches for right-handed neutrinos, Ref.~\cite{Datta:2025yow} established a similar complementarity for long-lived scalars using cosmic-string GW backgrounds, and Refs.~\cite{Ghoshal:2024gai, Cheek:2025gvx, Spalding:2026pmp} applied the same spectral logic to dark matter, axions and gravitinos. In each case the analysis was tied to one particle species, one production mechanism and, often, one detector, so the extracted reach could not be disentangled from model-specific input. More generic treatments exist for cosmic-string GW backgrounds, where an early matter era from heavy unstable particles leaves a characteristic imprint on the string spectrum~\cite{Cui:2018rwi, Gouttenoire:2019rtn}, and for the imprint of a scalar-dominated era on the inflationary GW background~\cite{DEramo:2019tit}; these works, however, did not map the imprint onto concrete decay portals and the corresponding laboratory LLP searches. The question raised in Ref.~\cite{Ghoshal:2026ros}, namely which properties of a decaying particle a GW background can actually measure, was formulated there only schematically. Here we answer it in a model-independent way: we show that the IMD imprint is controlled by $(m_X,\Gamma_X)$ alone, and that the leading mass dependence of the width, encoded in a single exponent $\alpha$, determines whether heavier particles produce stronger or weaker suppression, with the sign of this dependence flipping at $\alpha=1$. This criterion explains, from one formula, why gauge bosons and sub-electroweak HNLs behave oppositely and allows any future LLP model to be placed on the GW sensitivity maps without a dedicated calculation. We then treat a vector, a fermionic and a scalar LLP within a single pipeline---identical thermal-history, transfer-function and detector assumptions, and explicit thermalization boundaries derived for each portal---so that differences between the three cases reflect physics rather than differing conventions. Finally, we extend the detector set to the astrometric probe THEIA, the micro-Hertz space interferometer $\mu$ARES and deci-Hertz (DECIGO) probes, which together cover the nano- to deci-Hertz range relevant for LLPs that decay between the electroweak scale and BBN.

Concretely, the main novelty of this work is fourfold. First, we formulate a generic decay-width framework for thermally produced LLPs that trigger an IMD era. Second, we map this framework onto detector-relevant GW observables, emphasizing how the suppression frequency, suppression depth and signal-to-noise ratio respond to the LLP mass and decay width. Third, we benchmark the generic parametrization against exact decay calculations in representative models involving a gauged $B-L$ $Z^\prime$, heavy neutral leptons (HNLs) and a singlet scalar. Fourth, we quantify the complementarity between cosmological GW searches and laboratory LLP searches in these concrete scenarios. Our analysis adopts a phenomenological benchmarking strategy. We keep the tensor tilt $n_T$ free, and the detector forecasts use representative choices of $r$, $n_T$ and $T_\text{RH}$ specified in Sec.~\ref{sec:IGW}. These choices should be interpreted as benchmark assumptions for assessing detector reach, rather than model-independent predictions of inflation.

The paper is organized as follows: In Sec.~\ref{sec:frame}, we present the generic framework for IMD induced by LLP decay. In Sec.~\ref{sec:IGW} and~\ref{sec:GW}, we discuss the resulting suppression of inflationary primordial gravitational waves and estimate the observable impact on the signal-to-noise ratio for a range of GW experiments. In Sec.~\ref{sec:model}, we analyze the complementarity between GW searches and laboratory LLP searches in concrete scenarios involving a $Z^\prime$, HNLs and a singlet scalar. Finally, in Sec.~\ref{sec:con} we summarize our results and discuss future directions.

\section{Intermediate Matter Domination from Long-lived Particle Decay}
\label{sec:frame}

Particles that are sufficiently long-lived can contribute significantly to the total energy density of the Universe. In particular, once such particles become non-relativistic, their energy density redshifts with the scale factor as $a^{-3}$, more slowly than that of radiation, which scales as $a^{-4}$. If the particle lifetime is sufficiently long compared to the Hubble expansion rate, this leads to an intermediate matter-dominated (IMD) epoch prior to its decay. The eventual decay of these particles, governed by their decay width $\Gamma_X$, transfers energy back into the radiation bath (assuming the decay products are relativistic) and restores the standard radiation-dominated evolution. Consequently, if the particles are initially in thermal equilibrium, the presence and duration of the IMD phase are determined primarily by their mass and decay rate.

Various beyond-the-Standard-Model (BSM) particles, such as BSM gauge bosons, neutral heavy fermions and additional scalars, can act as viable LLP candidates. Independently of the underlying particle physics model, the cosmological evolution of the LLP energy density and the radiation bath is described by the coupled Boltzmann equations \cite{Giudice:2000ex, Allahverdi:2020bys},
\begin{align}
\label{eq:boltzrho}
    \dot{\rho}_X &=
    -3H(\rho_X+p_X)
    -\langle\Gamma_X\rangle(\rho_X-\rho_X^\text{eq}),
    \nonumber\\
    \dot{\rho}_R &=
    -4H\rho_R
    +\langle\Gamma_X\rangle(\rho_X-\rho_X^\text{eq}),
\end{align}
where $H = \sqrt{8\pi(\rho_X+\rho_R)/(3M_\text{Pl}^2)}$ is the Hubble expansion rate determined by the total energy density, and $M_\text{Pl}$ is the non-reduced Planck mass. In the radiation-dominated limit, this reduces to $H_{\rm rad}(T)=\sqrt{8\pi^3g_\star(T)/90}\,T^2/M_\text{Pl}$, where $g_\star(T)$ counts the effective relativistic degrees of freedom in the radiation bath. $\langle\Gamma_X\rangle$ denotes the effective energy-weighted decay rate of the LLP $X$, defined below. The quantities $\rho_X$ and $\rho_X^\text{eq}$ denote the actual and equilibrium energy densities of $X$, respectively, while $p_X$ is its pressure. The radiation energy density is given by
\begin{equation}
    \rho_R = \frac{\pi^2}{30}g_\star(T)T^4.
\end{equation}
We assume that the decay products of $X$ thermalize rapidly with the plasma after decay so that their contribution is automatically included in $g_\star(T)$. In the Boltzmann evolution of Fig.~\ref{fig:blz} and for the thermal yield of $X$, which is fixed when $X$ is relativistic at $T\gg$~GeV, we take the SM value $g_\star \approx 106.75$~\cite{Husdal:2016haj, Saikawa:2018rcs}. Since $T_{\rm dec}$ typically lies in the MeV--GeV range, where $g_\star$ and $g_{\star S}$ drop from $\mathcal{O}(100)$ to $10.75$ across the QCD transition, the temperature dependence $g_\star(T)$, $g_{\star S}(T)$ of Ref.~\cite{Saikawa:2018rcs} is used in Eq.~\eqref{eq:Tdec}, in $\langle g_\star\rangle$ of Eq.~\eqref{eq:dilution} and in the transfer function, Eq.~\eqref{eq:transfer1}, for both the standard and the IMD histories, so that the Standard-Model $g_\star$ evolution is not misidentified as an IMD-induced distortion. Since the LLP is non-relativistic during the IMD epoch, its contribution to $g_\star$ is negligible.

The equilibrium energy density is
\begin{equation}
    \rho_X^\text{eq} =
    \frac{g_X m_X^4}{2\pi^2 z^2}
    \left[3 K_2(z) + z K_1(z)\right],
\end{equation}
with $z = m_X/T$, where $g_X$ denotes the number of internal degrees of freedom of $X$ and $K_n(z)$ is the modified Bessel function of the second kind of order $n$.

To describe the transition between the relativistic (radiation-like) and non-relativistic (matter-like) regimes, we approximate the equation of state by
\begin{equation}
    p_X = 
    \begin{cases}
        \rho_X/3, & T > m_X, \\
        0,        & T < m_X.
    \end{cases}
\end{equation}
This reproduces the correct asymptotic behavior in both limits. Since the IMD epoch develops only after $X$ has become non-relativistic ($T\ll m_X$), the subsequent expansion history and the resulting GW signal are largely insensitive to the detailed interpolation around $T\approx m_X$. A treatment using the exact equation of state would mainly modify the narrow transition region while leaving the asymptotic evolution relevant for the present analysis essentially unchanged.

\subsection{Thermalization assumptions and range of validity}
The evolution equations in Eq.~\eqref{eq:boltzrho} should be understood as an effective relaxation description of energy exchange between the LLP population and the radiation bath. The term proportional to $\langle\Gamma_X\rangle(\rho_X - \rho_X^\text{eq})$ includes decays and inverse decays in the thermal bath, while additional scatterings or number-changing interactions are assumed to have established the initial thermal abundance whenever the plotted point is labelled as thermally populated. Once the LLP becomes non-relativistic, the subsequent IMD dynamics is controlled primarily by the frozen co-moving abundance and the total decay width, rather than by the detailed microscopic processes that maintained equilibrium at $T \gtrsim m_X$.

Our results therefore apply in the following regime. First, $X$ is assumed to have reached thermal equilibrium with the visible bath at early times or, equivalently, to have an initial abundance close to the thermal one. Second, the decay products are assumed to thermalize rapidly with the Standard Model plasma, so that their energy is counted in $\rho_R$ and the appropriate relativistic degrees of freedom are included in $g_\star$ and $g_{\star S}$. Third, the decay occurs before the onset of successful BBN in the phenomenologically allowed region. Fourth, we neglect hidden-sector cascade decays and temperature-dependent mass corrections after $T\ll m_X$. These assumptions isolate the cosmological effect of a thermally produced long-lived species and make the comparison between the exact model widths and the generic parametrization in Eq.~\eqref{eq:gamma} meaningful.

In general, LLPs capable of inducing an IMD era have sufficiently small decay rates that decays and inverse decays alone cannot bring them into thermal equilibrium. Additional production mechanisms are therefore typically required to establish a thermal LLP population. In the model plots below, regions where the relevant interactions are too weak to thermally populate the LLPs are marked separately.

\subsection{Long-lived Particle Decay Width}

In the Boltzmann Eqs.~\eqref{eq:boltzrho}, the intermediate matter-dominated regime is triggered by the out-of-equilibrium decay of a heavy particle $X$. Its total decay width depends on the available decay channels and is generally regulated by the couplings and masses involved. To capture the generic behaviour, we assume a single $n$-body decay channel, $X\to a,b,\dots$, and parametrize the total decay width as
\begin{align}
\label{eq:gamma}
    \Gamma_X =
    c\, y^2 m_X
    \left(\frac{m_X}{\Lambda}\right)^\alpha
    f\left(\frac{m_a}{m_X},\frac{m_b}{m_X},\dots\right).
\end{align}
Here, $c$ is a dimensionless coefficient collecting various constants: spin and color multiplicities, symmetry factors, phase-space factors, matrix-element normalizations and possible sums over open final states. The coupling $y$ denotes small dimensionless interaction strengths, or products thereof, of the underlying model controlling the LLP lifetime. The exponent $\alpha$ and scale $\Lambda$ encode the leading mass dependence of the dominant decay mode. For a simple effective interaction of mass dimension $d$ and associated operator scale $\Lambda$, and away from thresholds or additional phase-space suppression, the exponent is $\alpha = 2(d-4)$. Finally, the function $f$ contains threshold and final-state-mass effects. In the generic discussion we set $f = 1$ for decays into light final states, while the model sections below use exact widths whenever thresholds, changing branching fractions or multiple channels are important.

As a first example, consider the decay of a $U(1)_{B-L}$ gauge boson into a pair of light SM fermions, $Z'\to f\bar f$, via the interaction $g_{B-L}Q_f Z'_\mu \bar f\gamma^\mu f$ (the same sign convention as in Eq.~\eqref{eq:LZp} below; the vector current is Hermitian), where $g_{B-L}$ is the gauge coupling and $Q_f$ is the $B-L$ charge of the fermion. The corresponding partial decay width is
\begin{align}
    \Gamma(Z'\to f\bar f) =
    \frac{Q_f^2}{12\pi}
    g_{B-L}^2m_{Z'},
\end{align}
from which we identify $c = Q_f^2/(12\pi)$, $y = g_{B-L}$, $\alpha = 0$ and there is no additional mass scale $\Lambda$.

Another important example for an LLP is a heavy sterile (or right-handed) neutrino, often referred to as a heavy neutral lepton (HNL) $N$. While sterile under the SM gauge interactions, it has a mass-term induced active-sterile mixing $|V_{aN}| \ll 1$ with the active neutrinos $\nu_a$ ($a = e, \mu, \tau$). The HNL thus inherits the SM interactions of neutrinos with the gauge bosons $W$ and $Z$ as well as the SM Higgs $h$, suppressed by $V_{aN}$. For a Majorana HNL with $m_N \gg m_W,m_Z,m_h$, the leading two-body decays are therefore $N\to\ell W$, $N\to\nu Z$, $N\to\nu h$. Neglecting all masses apart from $m_N$ and assuming an active-sterile mixing $V_{aN}$ to a single SM lepton flavour, the total decay width is \cite{Atre:2009rg}
\begin{equation}
    \Gamma_N^{(2)} \sim
    \frac{G_F}{2\sqrt2\pi} |V_{aN}|^2 m_N^3,
\end{equation}
with the Fermi coupling $G_F$. We can thus identify $c = g^2/(16\pi)$ ($g$ is the weak coupling), $y = |V_{aN}|$, $\alpha = 2$ and $\Lambda = m_W$ in Eq.~\eqref{eq:gamma}. This assignment is not unique but the choice isolates the relevant exotic coupling $|V_{aN}|$ and the underlying interaction scale $m_W$ from SM electroweak physics.

For lighter HNLs with $m_N \ll m_W$, the gauge bosons are off-shell and the dominant decays are three-body, $N\to \ell_a f\bar f'$, $N\to \nu_a f\bar f$, with an approximate total decay width~\cite{Atre:2009rg}
\begin{equation}
    \Gamma_N^{(3)} \sim
    \frac{G_F^2}{96\pi^3}
    |V_{aN}|^2 m_N^5,
\end{equation}
up to $\mathcal{O}(1)$ numerical factors depending on the available final states. Here, we identify $c \approx G_F^2 m_W^4/(96\pi^3)$, $y = |V_{aN}|$, $\alpha = 4$ and $\Lambda = m_W$.

Assuming a Maxwell--Boltzmann distribution at the bath temperature with a time-dependent normalization, the energy-weighted decay rate entering Eq.~\eqref{eq:boltzrho} is
\begin{equation}
    \langle\Gamma_X\rangle =
    \frac{\Gamma_X}{K_1(z)/K_2(z)+3/z}.
\end{equation}
Thermal corrections to particle masses are expected to be relevant only around $T\gtrsim m_X$. Since the IMD epoch develops after the LLP has become non-relativistic, these corrections have a negligible impact on the subsequent evolution and are neglected throughout this work.

\begin{figure}[t!]
\centering
\includegraphics[width=0.49\textwidth]{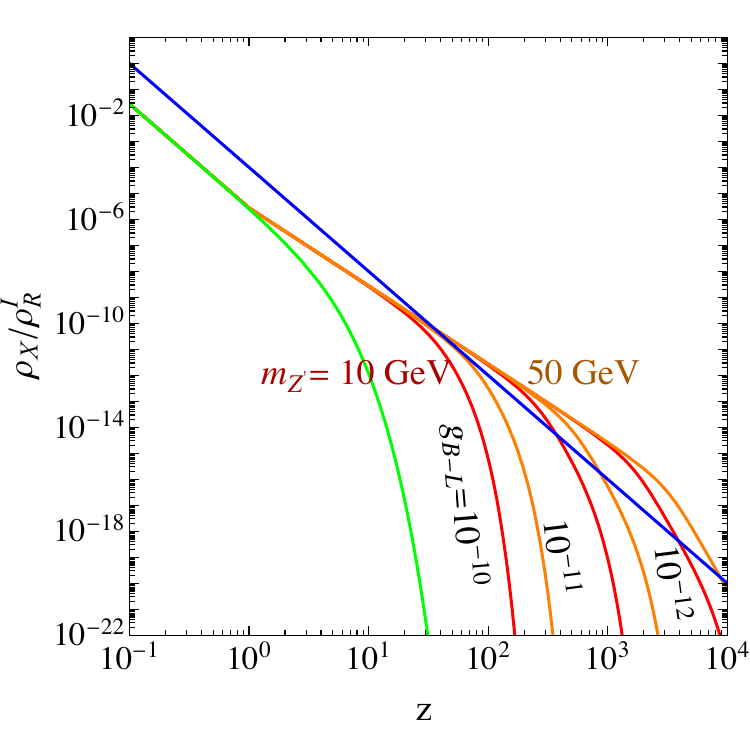}
\includegraphics[width=0.49\textwidth]{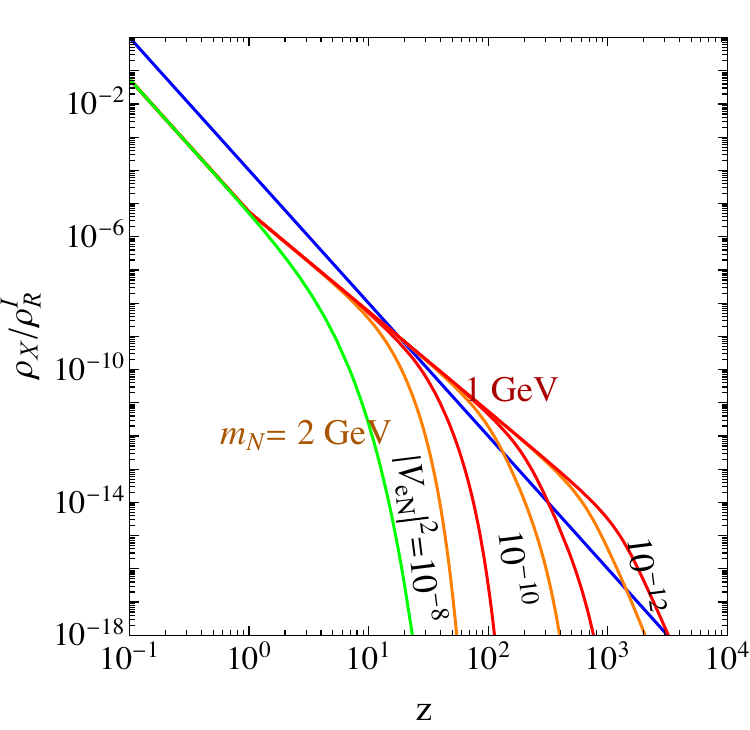}
\caption{Energy density of matter and radiation as a function of $z = m_X / T$ for two-body gauge boson decay (left) and three-body HNL decay (right). The red and orange curves denote $\rho_X$ for different values of $m_X$ and the corresponding coupling. The blue curve shows the radiation energy density $\rho_R$, while the green curve represents the equilibrium density $\rho_X^\text{eq}$. All energy densities are normalised to the radiation energy density $\rho_R^I$ at the initial value of $z$ of the numerical solution. The left panel assumes a fully thermal $Z^\prime$ ($g_X=3$); the right panel assumes three degenerate Majorana HNLs ($g_X=2$ each).}
\label{fig:blz}
\end{figure}
Figure~\ref{fig:blz} shows the evolution of the matter and radiation energy densities obtained by solving the Boltzmann Eqs.~\eqref{eq:boltzrho} for the two benchmark scenarios. In both cases, $\rho_X$ closely follows its equilibrium value until $z\gtrsim1$, after which it departs from equilibrium. For sufficiently long-lived benchmarks, it subsequently exceeds the radiation energy density at $z_{\rm dom}$, initiating an IMD epoch. The decay of $X$ at $z_{\rm dec}$ reheats the plasma and restores the standard radiation-dominated evolution. For the same initial yield and negligible decay before domination, the onset occurs at a similar $z_{\rm dom}$, primarily determined by the LLP abundance. By contrast, the decay epoch depends sensitively on both the LLP mass and coupling. Increasing the coupling enhances the decay width and therefore reduces $z_{\rm dec}$, shortening the duration of the IMD era, while increasing the LLP mass modifies $z_{\rm dec}$ according to the scaling of the decay width in Eq.~\eqref{eq:gamma}.

The temperature at which the LLP begins to dominate can be estimated by equating the non-relativistic energy density, $\rho_X = m_X Y_X s(T)$, with the radiation density, $\rho_R = \pi^2 g_\star T^4 / 30$. Using $s(T) = 2\pi^2 g_{\star S}T^3 / 45$, this gives
\begin{equation}
\label{eq:Tdom_general}
    T_\text{dom}\approx \frac{4}{3} m_X Y_X
    \frac{g_{\star S}(T_\text{dom})}{g_\star(T_\text{dom})}.
\end{equation}
For an initially thermal relativistic abundance with yield $Y_X \approx 0.28~(0.21)\times g_X/g_{\star S}$, and for $g_{\star S}\approx g_\star$, this reduces to an order-of-magnitude estimate $T_\text{dom} \approx 0.4\times(g_X/g_\star)m_X$. For relativistic decoupling at $g_{\star S}=106.75$ and $g_{\star S}/g_\star\simeq1$ at domination, these thermal-yield estimates give $T_\text{dom}\approx0.01m_X$ for a fully populated $Z^\prime$ ($g_X=3$) and $T_\text{dom}\approx0.016m_X$ for three Majorana HNLs ($g_X=6$ in total), corresponding to $z_\text{dom}\approx100$ and $\approx60$, respectively. We therefore use the compact estimate~\cite{Berbig:2023yyy, Borboruah:2024eha}
\begin{equation}
\label{eq:Tdom}
    T_\text{dom}\approx 0.004\times g_X \times m_X,
\end{equation}
while keeping in mind the mild dependence on the thermal yield (the coefficient $0.004$ corresponds to a bosonic species with $g_\star\simeq g_{\star S}\simeq106.75$; for fermions it is reduced by a factor $3/4$). Assuming that all $X$ particles decay instantaneously and that the decay products thermalize immediately with the radiation bath, such that $H(T_\text{dec}) \approx \Gamma_X$, the decay temperature is approximately
\begin{equation}
\label{eq:Tdec}
    T_\text{dec} \approx
    \left[
        \frac{90}{8\pi^3g_\star(T_\text{dec})}
    \right]^{1/4} \sqrt{\Gamma_X M_\text{Pl}}.
\end{equation}
These onset estimates assume negligible decay before domination; sufficiently rapid decay can prevent an IMD epoch. On the other hand, the decay epoch scales as $z_\text{dec}\propto m_X/\sqrt{\Gamma_XM_\mathrm{Pl}}$,
so that different values of the exponent $\alpha$ in Eq.~\eqref{eq:gamma} lead to different IMD durations. As we will show in the next section, the entropy injected by the decay of $X$ dilutes any pre-existing relic abundance. Since both the dilution factor and the decay epoch are governed by the same combination of $m_X$ and $\Gamma_X$, they exhibit the same parametric dependence on the LLP properties.

\subsection{Entropy Injection and the Dilution Factor}

The presence of an IMD era can significantly alter the spectral shape of the primordial GW background. The subsequent decay of LLPs into radiation leads to a substantial injection of entropy, which acts to dilute the energy density of any pre-existing relics. Specifically, this dilution accounts for the characteristic suppression of the GW amplitude for modes that entered the horizon during the IMD era, shifting the spectral peak and modifying the high-frequency slope. 

To quantify this effect, we define the dilution factor $\mathcal{D}$ as the ratio of total entropy after and before the decay event,
\begin{equation}
    \mathcal{D} 
    = \frac{S_\text{after}}{S_\text{before}} 
    = \frac{s(T_\text{dec}) a^3(T_\text{dec})}{s(T_\text{before}) a^3(T_\text{before})},
\end{equation}
To gain physical insight into the behavior of $\mathcal{D}$, it is instructive to consider the temperature evolution during the decay phase. We assume that the $X$ population dominates the energy density before decaying and instantaneously reheating the plasma at a time $t \approx \Gamma_X^{-1}$. At this transition, the Hubble parameter $H$ relates the energy densities as
\begin{equation}
    H^2 \approx \Gamma_X^2
    \approx \frac{8\pi}{3M_\mathrm{Pl}^2}\rho_X(T_\text{before})
    \approx \frac{8\pi}{3M_\mathrm{Pl}^2}\rho_R(T_\text{dec}).
\end{equation}
Given that the energy density of the non-relativistic species $X$ is $\rho_X \propto m_X T^3$, and $\rho_R \propto T^4$, we can extract the scaling relations
\begin{align}
    T_\text{before} \propto \left(\frac{\Gamma_X^2}{m_X}\right)^{1/3},
    \qquad
    T_\text{dec} \propto \Gamma_X^{1/2}.
\end{align}
Consequently, the temperature ratio scales as $T_\text{dec} / T_\text{before} \propto m_X^{1/3} \Gamma_X^{-1/6}$. 
Following the standard treatment in \cite{Scherrer:1984fd, Berbig:2023yyy, Borboruah:2024eha}, the full expression for the dilution factor can be analytically approximated as 
\begin{equation}
    \mathcal{D} \approx 
    \left[1 + 2.95\left(\frac{2\pi^2\langle g_\star(T) \rangle}{45}\right)^{1/3} 
    \left(\frac{Y_X^2 m_X^2}{M_\text{Pl}\Gamma_X}\right)^{2/3}\right]^{3/4}.
\label{eq:dilution}
\end{equation}

Eq.~\eqref{eq:dilution} is used as a semi-analytic guide to the scaling of the entropy injection.
To validate the approximation, we integrate Eq.~\eqref{eq:boltzrho} and obtain $\mathcal D_{\rm num}$ from the ratio of final to initial comoving entropy. Table~\ref{tab:dilution_check} compares the two estimates at four benchmark points.
\begin{table}[!htbp]
\centering
\caption{Numerical and fitted dilution factors and peak LLP-to-radiation density ratio.}
\label{tab:dilution_check}
\begin{ruledtabular}
\begin{tabular}{cccc}
    $q=T_{\rm dom}/T_{\rm dec}$ & $\mathcal D_{\rm num}$ & $\mathcal D$ from Eq.~\eqref{eq:dilution} & $\max_t(\rho_X/\rho_R)$ \\
    \hline
    1.01 & 1.9786 & 1.7469 & 0.567 \\
    1.50 & 2.4667 & 2.2053 & 0.819 \\
    2.00 & 2.9702 & 2.6921 & 1.066 \\
    10.00 & 11.2756 & 11.0020 & 4.357 \\
\end{tabular}
\end{ruledtabular}
\end{table}
 Eq.~\eqref{eq:dilution} can be treated as a good approximation, and we take it in the following calculation.

By substituting the mass-dependence of the decay width from Eq.~\eqref{eq:gamma} into Eq.~\eqref{eq:dilution}, we identify three distinct regimes for the entropy injection: For $\alpha < 1$, $\mathcal{D}$ increases with $m_X$, leading to stronger dilution for heavier masses. For $\alpha = 1$, $\mathcal{D}$ is approximately independent of the mass $m_X$. For $\alpha > 1$, $\mathcal{D}$ decreases with $m_X$ and entropy injection is suppressed for heavier masses. Equivalently, in the large-dilution limit Eq.~\eqref{eq:dilution} gives $\mathcal{D}\propto m_X/\sqrt{\Gamma_X}$. Since Eq.~\eqref{eq:gamma} implies $\Gamma_X\propto m_X^{1+\alpha}$ for fixed coupling and $\Lambda$, one obtains  
\begin{equation}
\mathcal{D}\propto m_X^{(1-\alpha)/2}
\label{eq:dilutiondecay}.
\end{equation}
The sign of the mass dependence therefore flips at $\alpha=1$: heavier particles enhance the entropy injection for renormalizable two-body decays with $\alpha<1$, but reduce it for sufficiently high-dimensional or off-shell decays with $\alpha>1$. This scaling is the main reason why the $Z^\prime$ and sub-electroweak HNL examples below behave oppositely as their masses are increased.

\section{Primordial Gravitational Wave Generation and Propagation}
\label{sec:IGW}

\subsection{Primordial tensor spectrum and benchmark inputs}
After inflation, primordial tensor modes propagate through the expanding Universe. A mode remains approximately frozen outside the Hubble horizon and subsequently redshifts after horizon re-entry; the resulting present-day spectrum therefore depends both on the primordial tensor power spectrum and on the post-inflationary expansion history~\cite{Berbig:2023yyy, Borboruah:2024eal, Borboruah:2024eha, Ghoshal:2024gai}. We write
\begin{equation}
\label{eq:OmegaGW}
    \Omega_{\rm GW}(k)
    =\frac{1}{12}\left(\frac{k}{a_0H_0}\right)^2
    T_T^2(k)P_T^{\rm prim}(k),
\end{equation}
where $a_0=1$, $H_0\simeq2.2\times10^{-4}~{\rm Mpc}^{-1}$~\cite{Datta:2022tab}, $P_T^{\rm prim}$ is the primordial tensor spectrum and $T_T$ is the transfer function. The temperature at which a given mode enters the horizon is approximately~\cite{Nakayama:2008wy}
\begin{equation}
\label{eq:Tin}
    T_{\rm in}=5.8\times10^6~{\rm GeV}
    \left(\frac{106.75}{g_\star(T_{\rm in})}\right)^{1/6}
    \left(\frac{k}{10^{14}~{\rm Mpc}^{-1}}\right).
\end{equation}
We parameterize the primordial tensor spectrum as
\begin{equation}
\label{eq:PTprim}
    P_T^{\rm prim}(k)=A_T(k_\star)\left(\frac{k}{k_\star}\right)^{n_T},
    \qquad
    A_T(k_\star)=A_S(k_\star)r,
\end{equation}
with $k_\star=0.05~{\rm Mpc}^{-1}$ and $A_S(k_\star)=2.0989\times10^{-9}$~\cite{Planck:2018jri}. The BICEP/Keck and Planck bound gives $r\leq0.035$~\cite{BICEP:2021xfz}; building on current $B$-mode polarimeters such as BICEP/Keck~\cite{BICEP:2021xfz} and SPT-3G~\cite{SPT-3G:2021eoc}, future CMB experiments such as CMB-Bharat, CMB-S4, CMB-HD and LiteBIRD aim at sensitivities around $r\sim\mathcal{O}(10^{-3})$~\cite{CMB-bharat,CMB-S4:2020lpa,CMB-HD:2022bsz,CMB-S4:2022ght,LiteBIRD:2023zmo}.

For canonical single-field slow-roll inflation with a Bunch-Davies initial state, $n_T\simeq-r/8$~\cite{Liddle:1993fq}. Since our goal is to use GWs as a phenomenological probe of pre-BBN expansion histories, we instead keep $n_T$ free. Blue-tilted spectra can arise in several non-minimal inflationary scenarios, including string-inspired models, modified gravity, particle production during inflation, super-inflation, G-inflation, axion-gauge dynamics and Einstein-Gauss-Bonnet inflation~\cite{Brandenberger:2006xi, Baldi:2005gk, Kobayashi:2010cm, Calcagni:2004as, Deppisch:2008bp, Calcagni:2013lya, Cook:2011hg, Mukohyama:2014gba, Kuroyanagi:2020sfw, Fujita:2018ehq, Anber:2009ua, Adshead:2016omu, Adshead:2017hnc, Caldwell:2017chz, Dimastrogiovanni:2018xnn, Oikonomou:2021kql}. Unless stated otherwise, the detector forecasts below use the benchmark values
\begin{equation}
\label{eq:inflation_benchmark}
    r=0.035,\qquad n_T=0.3,\qquad T_{\rm RH}=10^9~{\rm GeV}.
\end{equation}
These choices are benchmark inputs for assessing detector reach, not model-independent predictions of inflation. The existence and scaling of the IMD suppression are controlled by $(m_X,\Gamma_X)$, while the observability of the suppression depends on the primordial tensor amplitude and tilt.

\subsection{Transfer functions through standard and IMD histories}
The transfer function can be written as~\cite{Watanabe:2006qe, Boyle:2007zx, Kuroyanagi:2014nba}
\begin{equation}
\label{eq:transfer1}
    T_T^2(k)=
    \Omega_m^2
    \left(\frac{g_\star(T_{\rm in})}{g_\star^0}\right)
    \left(\frac{g_{\star S}^0}{g_{\star S}(T_{\rm in})}\right)^{4/3}
    \left(\frac{3j_1(z_k)}{z_k}\right)^2F(k),
\end{equation}
where $g_\star^0=3.36$, $g_{\star S}^0=3.91$, $\Omega_m=0.31$~\cite{Datta:2022tab}, $z_k=k\tau_0$ and $\tau_0=2/H_0$. For the frequencies of interest, $z_k\gg1$. In the standard thermal history,
\begin{equation}
\label{eq:Fstandard}
    F_{\rm standard}(k)=
    T_1^2\left(\frac{k}{k_{\rm eq}}\right)
    T_2^2\left(\frac{k}{k_{\rm RH}}\right),
\end{equation}
whereas an IMD epoch generated by the decay of $X$ gives~\cite{Berbig:2023yyy,Borboruah:2024eha}
\begin{equation}
\label{eq:FIMD}
    F_{\rm IMD}(k)=
    T_1^2\left(\frac{k}{k_{\rm eq}}\right)
    T_2^2\left(\frac{k}{k_{\rm dec}}\right)
    T_3^2\left(\frac{k}{k_{\rm dec-S}}\right)
    T_2^2\left(\frac{k}{k_{\rm RH-S}}\right).
\end{equation}
The relevant scales are
\begin{align}
    k_{\rm eq}&=7.1\times10^{-2}~{\rm Mpc}^{-1}\,\Omega_m h^2,\nonumber\\
    k_{\rm dec}&=1.7\times10^{14}~{\rm Mpc}^{-1}
    \left(\frac{g_{\star S}(T_{\rm dec})}{106.75}\right)^{1/6}
    \left(\frac{T_{\rm dec}}{10^7~{\rm GeV}}\right),\nonumber\\
    k_{\rm RH}&=1.7\times10^{14}~{\rm Mpc}^{-1}
    \left(\frac{g_{\star S}(T_{\rm RH})}{106.75}\right)^{1/6}
    \left(\frac{T_{\rm RH}}{10^7~{\rm GeV}}\right),\nonumber\\
    k_{\rm dec-S}&=k_{\rm dec}\mathcal{D}^{2/3},
    \qquad
    k_{\rm RH-S}=k_{\rm RH}\mathcal{D}^{-1/3}.
\end{align}
Here $T_{\rm dec}$ is defined in Eq.~\eqref{eq:Tdec}, $T_{\rm RH}$ is the inflaton reheating temperature and $\mathcal{D}$ is the entropy dilution factor in Eq.~\eqref{eq:dilution}. The fitting functions are~\cite{Kuroyanagi:2014nba}
\begin{align}
\label{eq:transfer}
    T_1^2(x)&=1+1.57x+3.42x^2,\nonumber\\
    T_2^2(x)&=(1-0.22x^{3/2}+0.65x^2)^{-1},\nonumber\\
    T_3^2(x)&=1+0.59x+0.65x^2.
\end{align}
The IMD feature is characterized by the frequency at which the spectrum begins to depart from the standard result,
\begin{equation}
\label{eq:fsup}
    f_{\rm sup}\simeq2.7\times10^{-8}~{\rm Hz}
    \left(\frac{T_{\rm dec}}{{\rm GeV}}\right),
\end{equation}
and by the approximate high-frequency suppression factor
\begin{equation}
\label{eq:Rsup}
    R_{\rm sup}\equiv
    \frac{\Omega_{\rm GW}^{\rm IMD}}{\Omega_{\rm GW}^{\rm std}}
    \simeq \mathcal{D}^{-4/3}.
\end{equation}
In the large-dilution regime, $\mathcal{D}\propto m_X/\sqrt{\Gamma_X}$. Thus $\Gamma_X\propto m_X$ for a renormalizable $Z^\prime$ decay implies stronger suppression for larger $m_X$, whereas the sub-electroweak HNL scaling $\Gamma_N\propto m_N^5$ implies weaker suppression for larger $m_N$.

\section{Gravitational Wave Detection and Sensitivity}
\label{sec:GW}

\subsection{Detector curves and signal-to-noise ratio}
GW experiments usually report strain-noise information rather than directly reporting $\Omega_{\rm GW}$. For the sensitivity curves used here we work with an effective energy-density sensitivity,
\begin{equation}
\label{eq:Omegaexp}
    \Omega_{\rm exp}(f)h^2=
    \frac{2\pi^2 f^2}{3H_0^2}h_{\rm GW}^2(f)h^2,
\end{equation}
Here, $h_{\rm GW}(f)$ denotes the dimensionless characteristic strain associated with the effective noise, while $h=H_0/(100\,{\rm km\,s^{-1}\,Mpc^{-1}})$ is the reduced Hubble parameter. The precise conversion depends on the detector type, observation strategy and convention used for the quoted strain curve. We use the public sensitivity/noise-curve conventions and compilations of Refs.~\cite{Schmitz:2020syl, Moore:2014lga}, supplemented by the detector design references for EPTA, SKA, $\mu$ARES/THEIA, LISA, DECIGO, BBO, LIGO/aLIGO and ET~\cite{EPTA:2023fyk, Janssen:2014dka, Badurina:2019hst, LISA:2017pwj, Kawamura:2020pcg, Crowder:2005nr, LIGOScientific:2025bgj, Punturo:2010zz}~\footnote{The effective THEIA noise spectrum is calibrated to reproduce the 20-year, $\mathrm{SNR}=10$ power-law-integrated sensitivity of Ref.~\cite{Garcia-Bellido:2021zgu}.}. We estimate the signal-to-noise ratio as
\begin{equation}
\label{eq:SNR}
    {\rm SNR}=\left[\tau\int_{f_{\rm min}}^{f_{\rm max}}df
    \left(\frac{\Omega_{\rm GW}(f)h^2}{\Omega_{\rm exp}(f)h^2}\right)^2\right]^{1/2},
\end{equation}
where the observation time is taken as $\tau=4$~years for LISA and DECIGO, $\tau=7$~years for $\mu$ARES and $\tau=20$~years for THEIA (the latter following the long-baseline astrometric scenario of Ref.~\cite{Garcia-Bellido:2021zgu}), and the integral is taken over the frequency window of the given experiment. We adopt $\text{SNR} > 10$ as a representative detection criterion~\cite{Caprini:2018mtu, Breitbach:2018ddu}.
\subsection{Benchmark spectra and generic reach}

\begin{figure}[t!]
\centering
\includegraphics[width=0.49\textwidth]{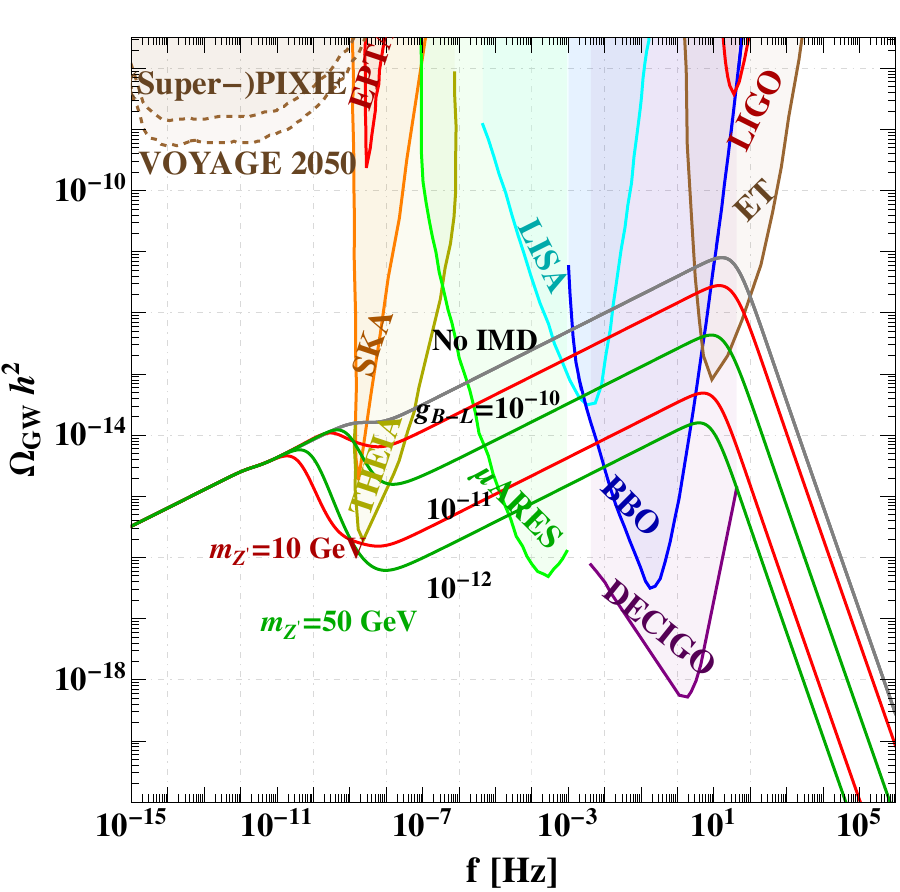}
\includegraphics[width=0.49\textwidth]{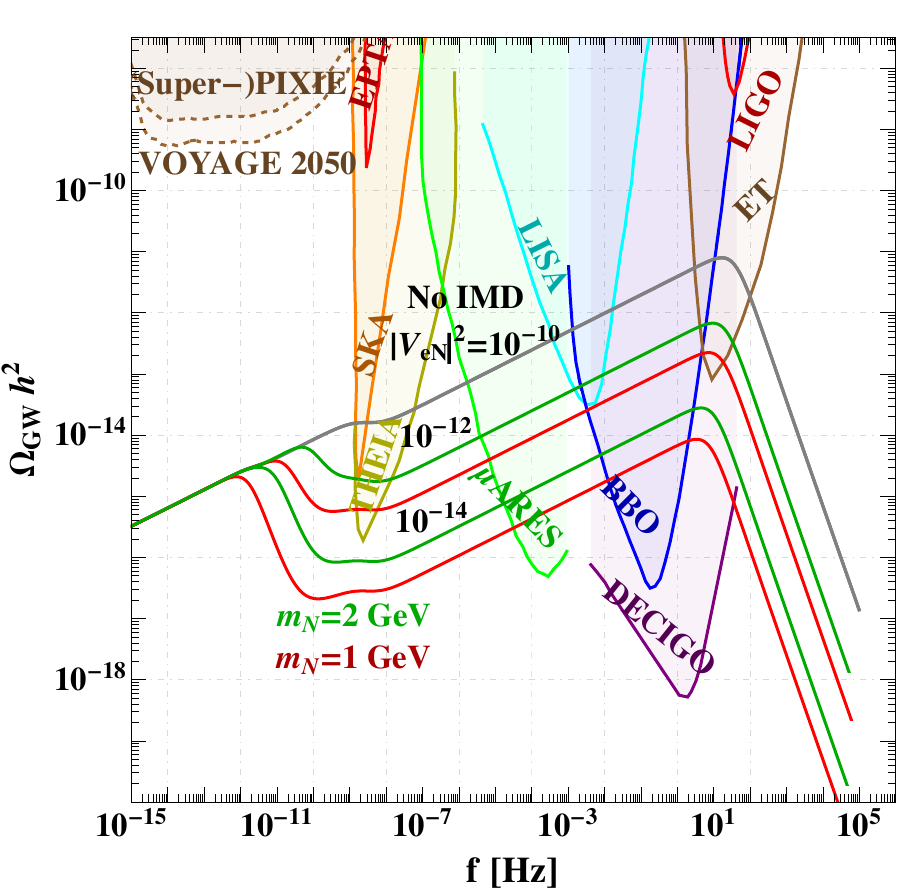}
\caption{Spectra of primordial gravitational waves in the presence of an IMD epoch induced by a long-lived $B-L$ $Z^\prime$ (left) and an HNL (right) for different LLP masses and couplings. The left panel assumes one thermal longitudinal $Z^\prime$ degree of freedom. The gray curve indicates the spectrum without IMD, where we take 
$n_T=0.3$, $r=0.035$ and $T_\text{RH}=10^9$~GeV. The shaded regions indicate the projected sensitivities of the GW observatories discussed in Sec.~\ref{sec:GW}; EPTA, SKA, (Super-)PIXIE, Voyage~2050, BBO, LIGO and ET are shown for orientation only and are not included in the SNR analysis.}
\label{fig:spe}
\end{figure}
In Fig.~\ref{fig:spe}, we show the spectra of inflationary primordial gravitational waves including the effect of an IMD epoch induced by a long-lived $B-L$ $Z^\prime$ (left panel) or HNL (right panel). The gray curve indicates the spectrum without IMD, where the primordial GW spectrum is modeled using $n_T=0.3$, $r=0.035$ and $T_\text{RH}=10^9$~GeV. The coloured regions indicate the projected sensitivities of the GW observatories. Of these, only LISA, THEIA, $\mu$ARES and DECIGO enter the SNR analysis below; the remaining curves (EPTA, SKA, (Super-)PIXIE, Voyage~2050, BBO, LIGO and ET) are displayed to indicate the overall frequency coverage of current and planned facilities.

The spectrum undergoes a suppression above the characteristic frequency in Eq.~\eqref{eq:fsup}. The different spectra shown in Fig.~\ref{fig:spe} correspond to different LLP masses and couplings. For sufficiently long decay lifetimes, an IMD epoch is established and the GW spectrum is suppressed for frequencies above the characteristic suppression frequency $f_\text{sup}$. This effect becomes stronger for longer-lived particles, corresponding to smaller couplings. As predicted by Eq.~\eqref{eq:dilution}, the $Z^\prime$ and HNL benchmarks exhibit opposite dependencies on the LLP mass due to their different decay-width scalings. 

For the $Z^\prime$ benchmark, $\alpha=0$ implies $\Gamma_X\propto m_X$. Consequently, $\mathcal{D}\propto m_X/m_X^{1/2}\propto m_X^{1/2}$, such that a heavier $Z^\prime$ leads to a larger dilution factor and therefore a stronger suppression of the GW spectrum. In contrast, for HNLs, $\alpha=4$ gives $\Gamma_X\propto m_X^5$ in the approximate three-body scaling limit, resulting in $\mathcal{D}\propto m_X/m_X^{5/2}\propto m_X^{-3/2}$. Consequently, heavier HNLs produce a smaller dilution factor and a weaker suppression of the GW spectrum. The suppression of the GW spectrum induced by entropy injection leads to a modification of the signal-to-noise ratio relative to the standard cosmological history without an IMD epoch. We quantify this effect using the relative signal-to-noise ratio $\text{SNR}_\text{rel}$ defined in Eq.~\eqref{eq:delSNRoverSNR}. Consequently, GW observations become sensitive to the parameter space of the LLP responsible for the IMD epoch.

\begin{figure}[t!]
\centering
    \includegraphics[width=0.49\textwidth]{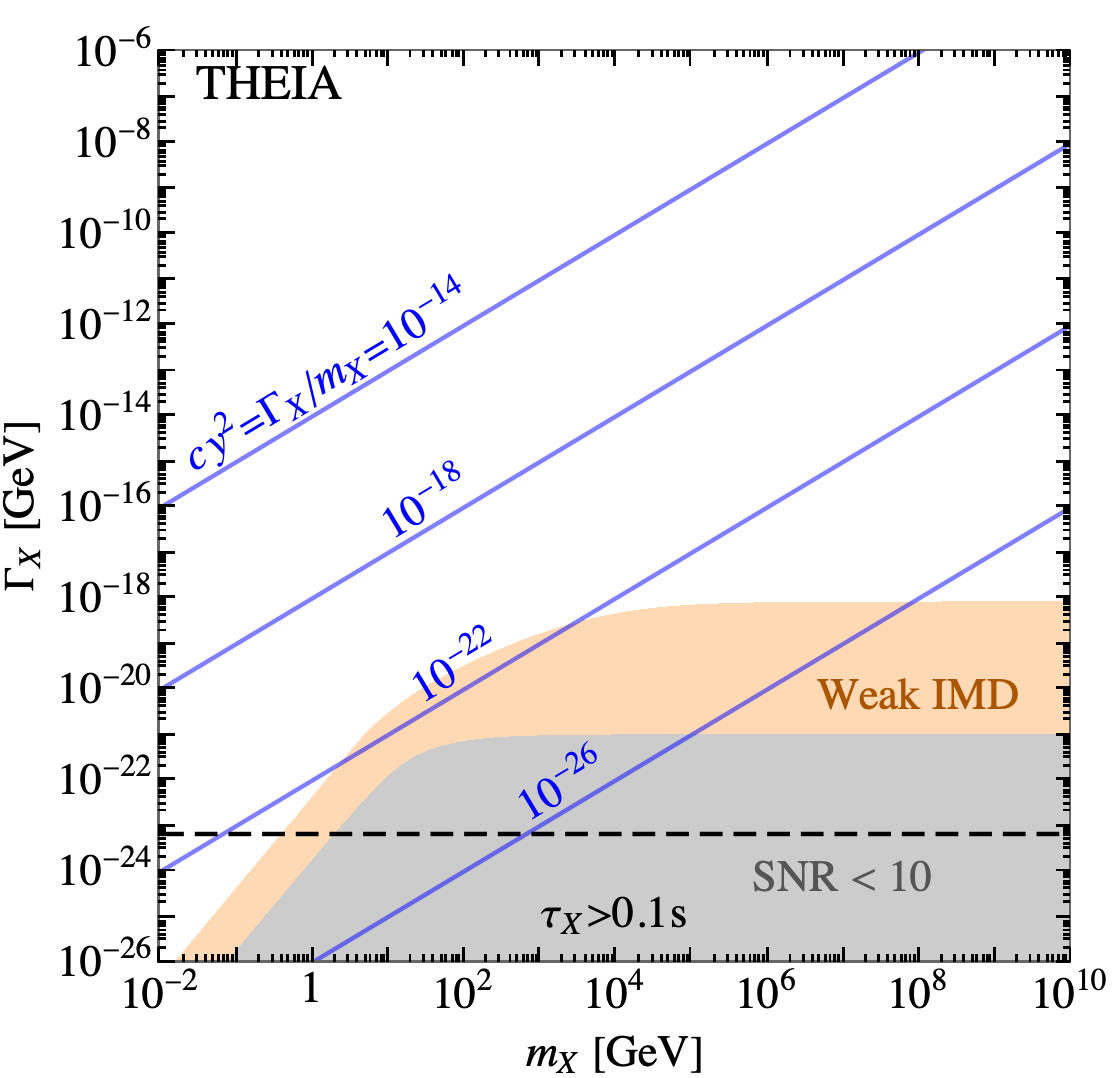}
    \includegraphics[width=0.49\textwidth]{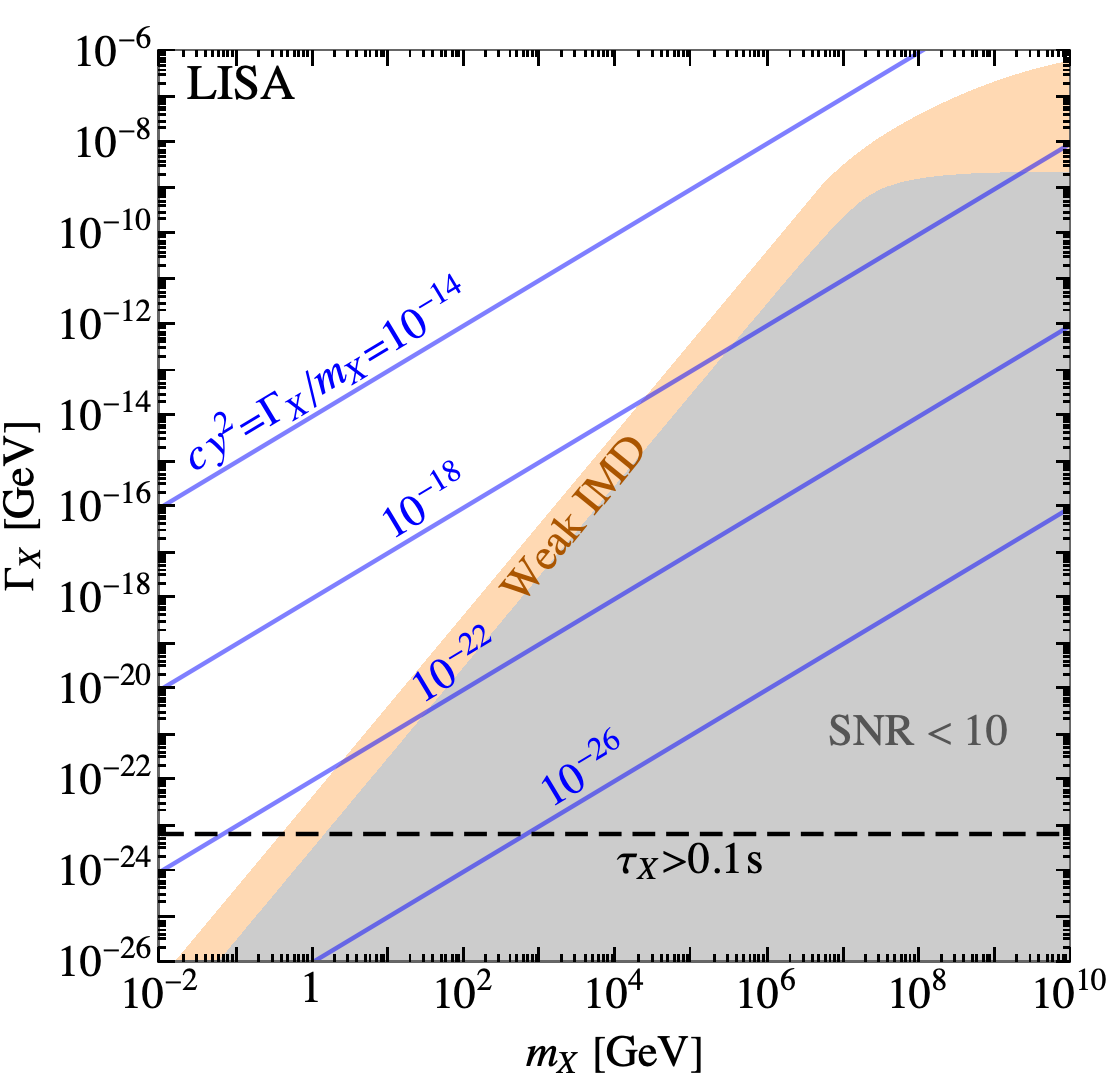}
    \caption{Projected sensitivity of THEIA (left) and LISA (right) on the decay width $\Gamma_X$ and mass $m_X$ of an exotic particle. The orange and gray regions correspond to weak IMD ($3\times 10^{-3} < \text{SNR}_\text{rel} < 0.9$) and undetectable GWs ($\text{SNR}_\text{IMD} < 10$), respectively. The horizontal black dashed line indicates a proper decay time of $\tau_X = 0.1$~sec. The diagonal blue lines denote constant values of the coupling strength $c y^2$, assuming a two-body decay width $\Gamma_X = c y^2 m_X$.}
\label{fig:generic}
\end{figure}
In the generic scenario considered here where the IMD period is triggered by a single exotic particle $X$ decaying to SM particles, the relevant parameter space can be simply described in terms of $m_X$ and $\Gamma_X$. This is used in Fig.~\ref{fig:generic}, showing the projected sensitivities of THEIA (left) and LISA (right) to the presence of such an IMD epoch. {We use the Fermi--Dirac yield of one relativistically decoupled Majorana fermion ($g_X=2$),
\begin{equation}
Y_X=\frac{135\zeta(3)}{4\pi^4 g_{\star S}}\simeq0.00390,
\end{equation}} with $g_{\star S}=106.75$.

To quantify the suppression of GWs caused by an IMD period, we define
\begin{equation}
\label{eq:delSNRoverSNR}
    \text{SNR}_\text{rel} = 1 - 
    \frac{\text{SNR}_\text{IMD}}{\text{SNR}_\text{std}}.
\end{equation}
The coloured regions shown in the figure, and throughout below, use $3\times 10^{-3} < \text{SNR}_\text{rel} < 0.9$ as a practical weak-to-moderate IMD range (Orange, ``Weak IMD''). The lower value marks the onset of a visible fractional distortion in the plotted scans, while $\text{SNR}_\text{rel} \approx 0.9$ denotes an order-one loss of signal power and is labelled ``Strong IMD'' (Red). The gray region indicates undetectable GW, where the suppressed spectrum fails the detectability requirement, $\text{SNR}_\text{IMD} < 10$. These thresholds are operational definitions for comparing parameter-space regions; they are not a substitute for a full detector-specific parameter-estimation analysis.

\begin{figure}[t!]
\centering
    \includegraphics[width=0.49\textwidth]{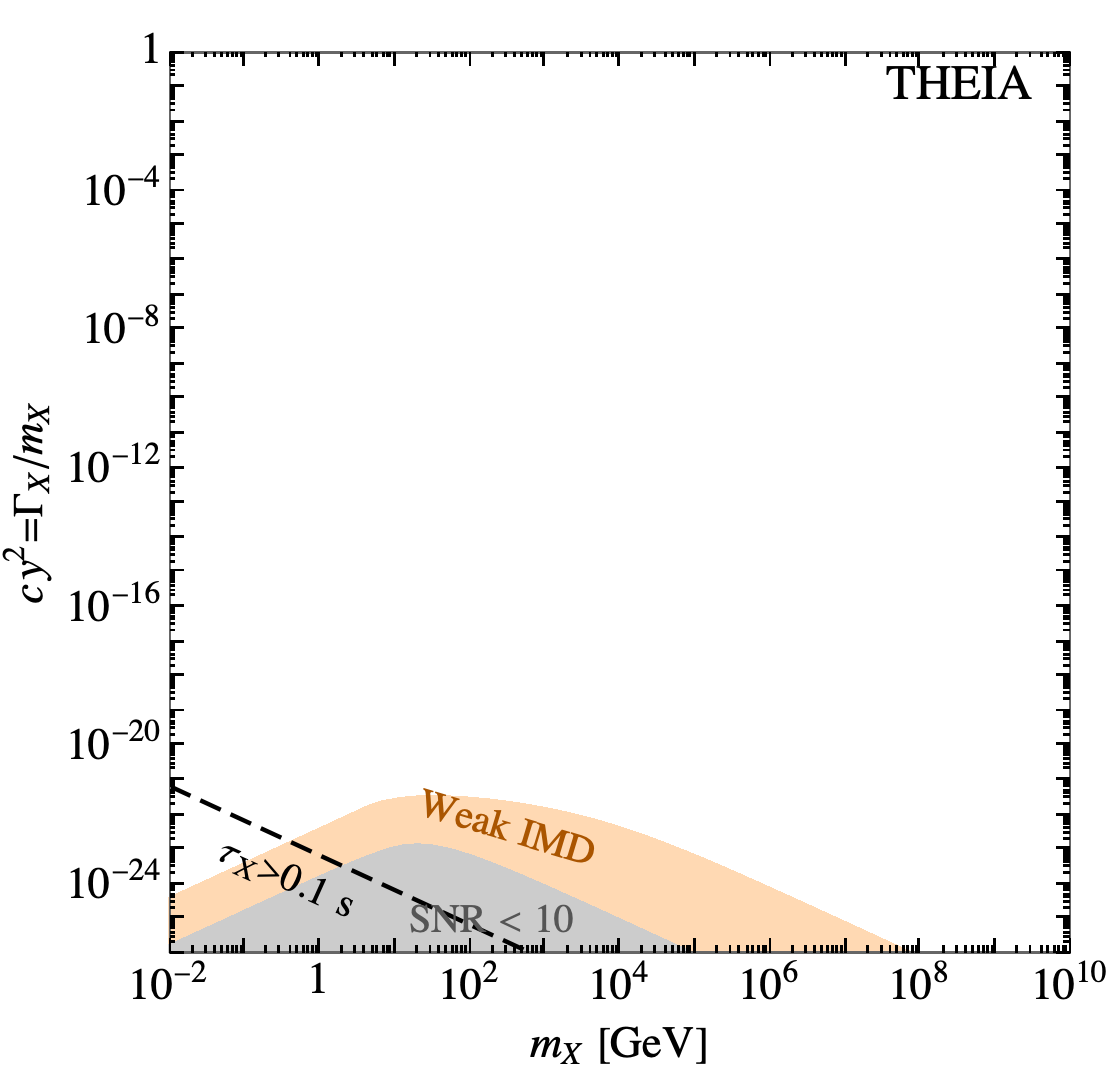}
    \includegraphics[width=0.49\textwidth]{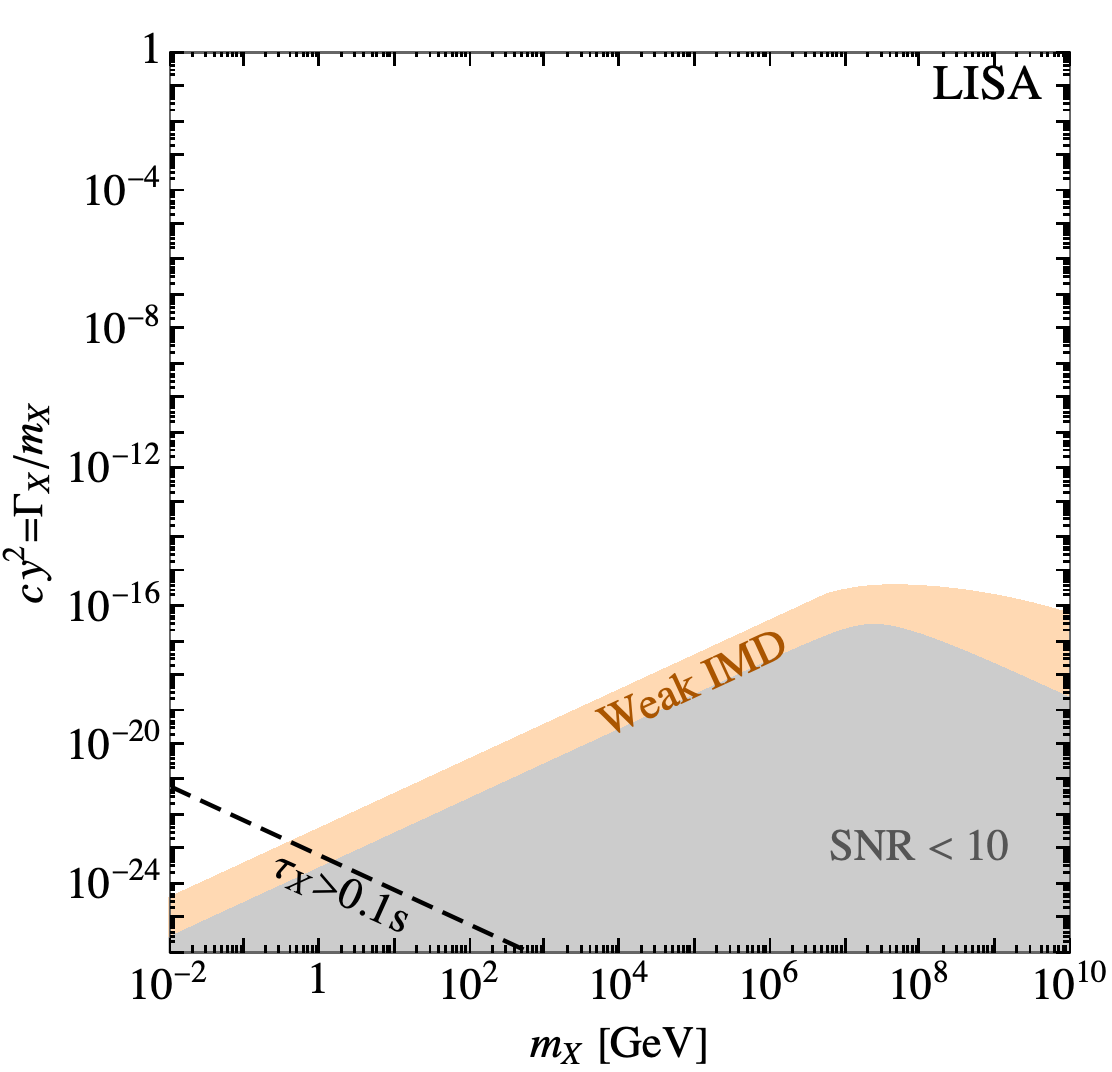}
    \caption{Projected sensitivity of THEIA (left) and LISA (right) on the decay width $\Gamma_X$ and mass $m_X$ of an exotic particle decaying via a two-body decay scaling as $\Gamma_X = cy^2 m_X$ ($\alpha = 0$). The orange and gray regions correspond to weak IMD ($3\times 10^{-3} < \text{SNR}_\text{rel} < 0.9$) and undetectable GWs ($\text{SNR}_\text{IMD} < 10$), respectively. The diagonal black dashed line indicates a proper decay time of $\tau_X = 0.1$~sec, used as an illustrative BBN lifetime benchmark.}
\label{fig:generic-parametrization0}
\end{figure}

\begin{figure}[t!]
\centering
    \includegraphics[width=0.49\textwidth]{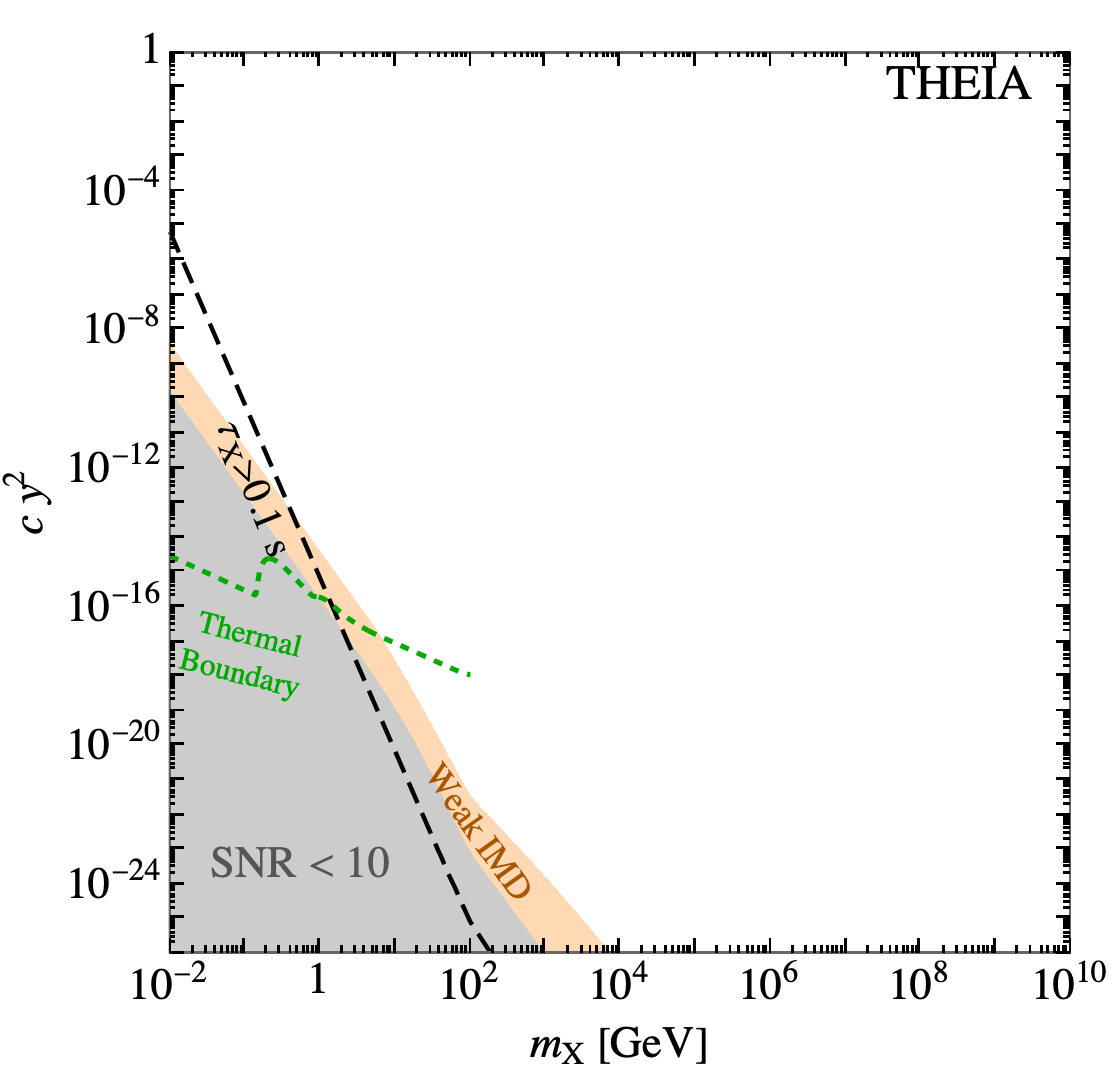}
    \includegraphics[width=0.49\textwidth]{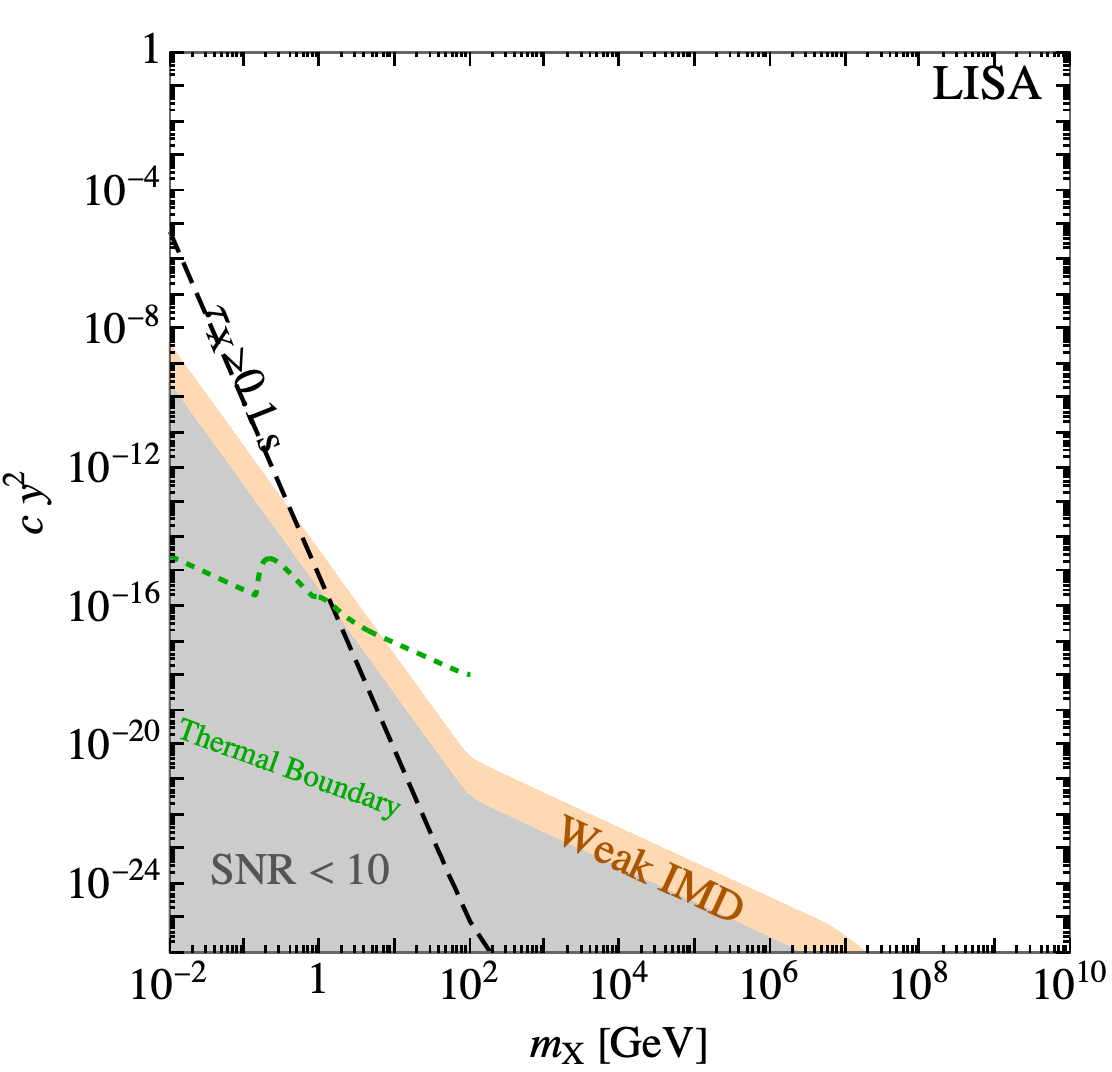}
    \caption{As Fig.~\ref{fig:generic-parametrization0}, but for an HNL-like decay scenario with $\alpha = 4$ below and $\alpha = 2$ above an operator scale $\Lambda = 10^2$~GeV.}
\label{fig:generic-parametrization24-100}
\end{figure}

\begin{figure}[t!]
\centering
    \includegraphics[width=0.49\textwidth]{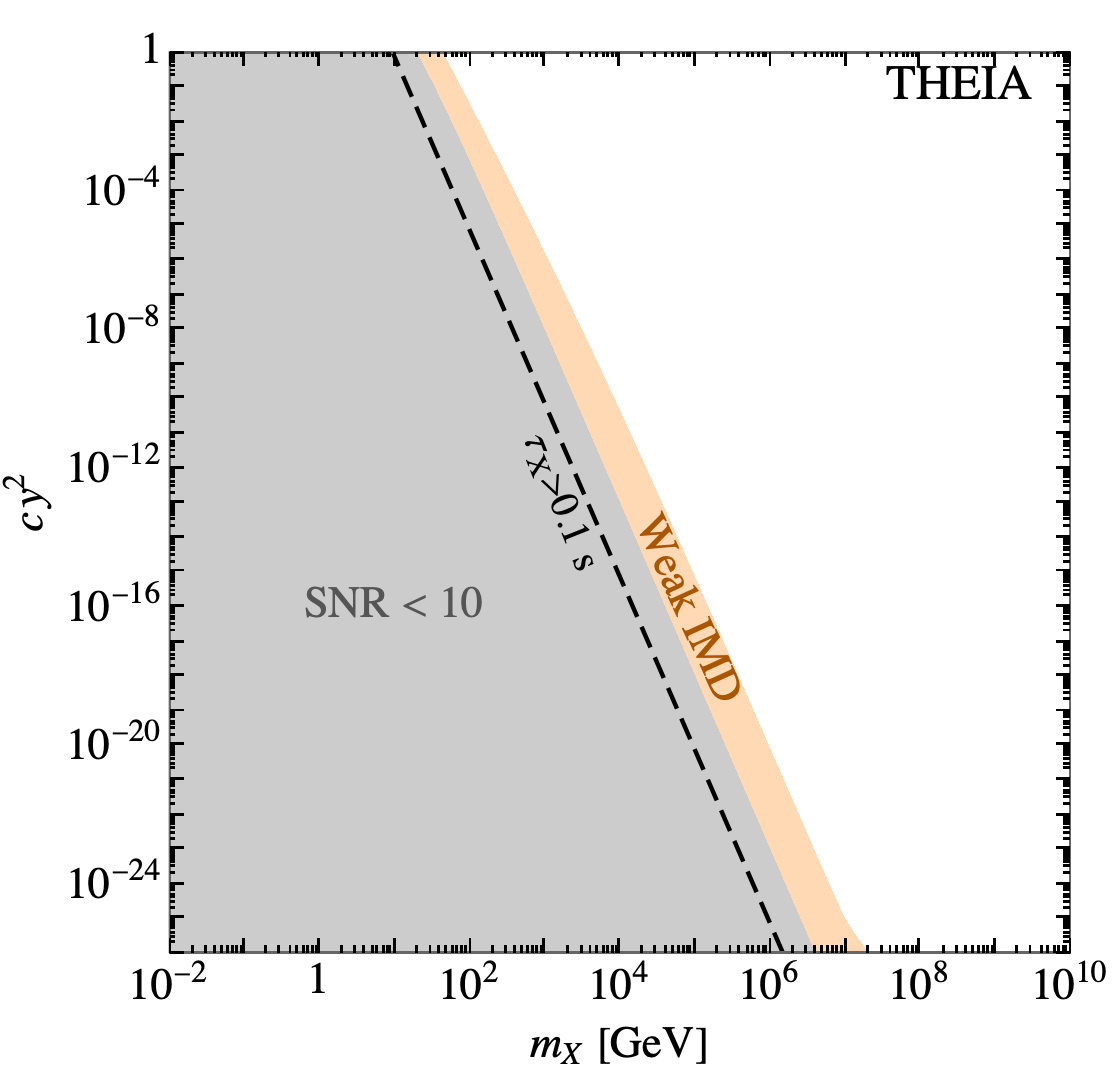}
    \includegraphics[width=0.49\textwidth]{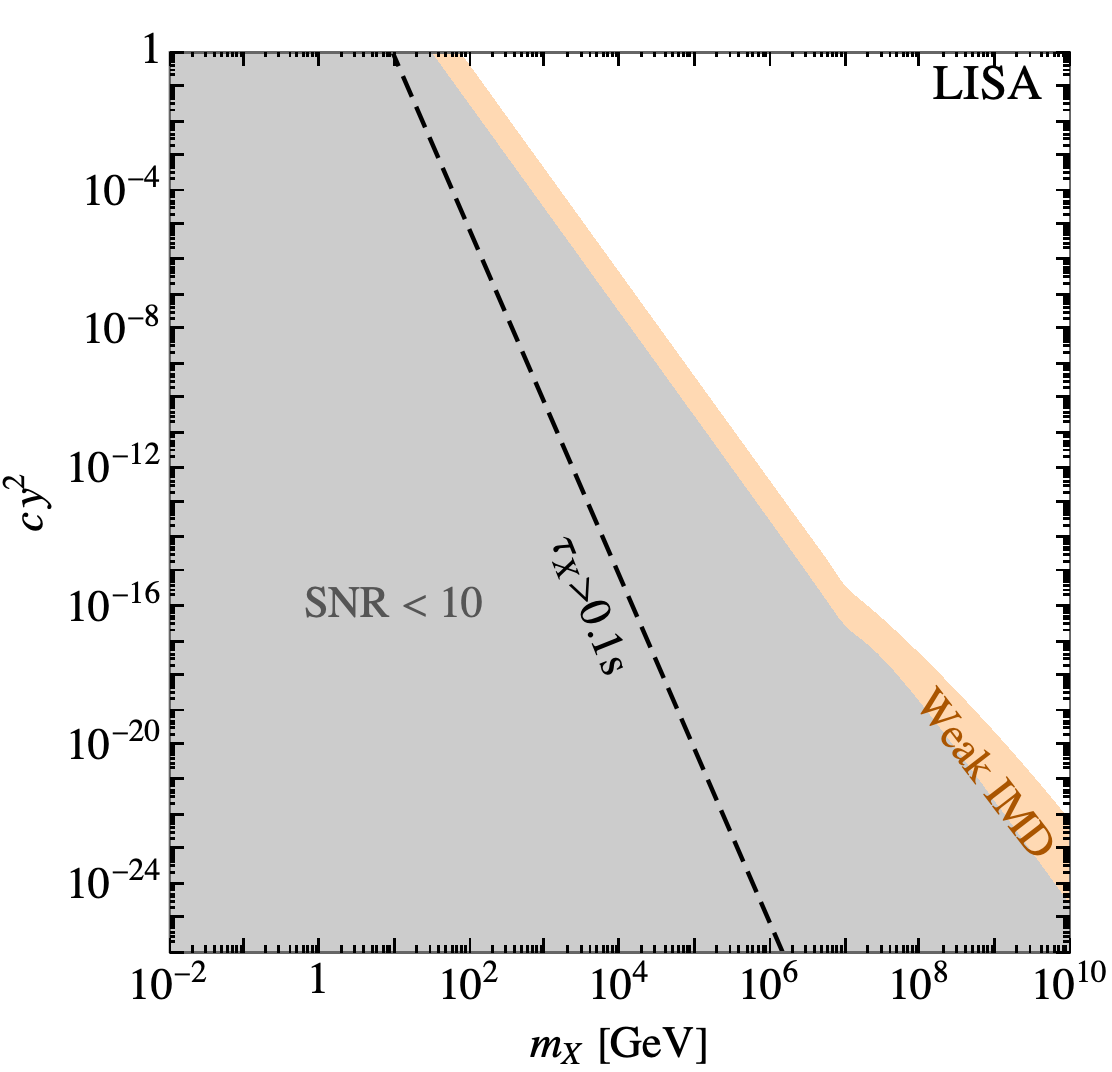}
    \caption{As Fig.~\ref{fig:generic-parametrization24-100}, but with an operator scale $\Lambda = 10^7$~GeV.}
\label{fig:generic-parametrization24-1000}
\end{figure}

Fig.~\ref{fig:generic} demonstrates that GW observatories are sensitive to the presence of (relatively) long-lived, exotic particles ($\Gamma_X \ll m_X$) over a broad range of masses from $m_X \approx 100$~MeV up to the  reheating temperature, $m_X \approx T_\text{RH}$. Points with $m_X > T_\text{RH}=10^9$~GeV in Figs.~\ref{fig:generic}--\ref{fig:generic-parametrization24-1000} are shown only to display the asymptotic behaviour of the scans; there, $X$ is Boltzmann suppressed at reheating and the thermal-abundance assumption of Sec.~\ref{sec:frame} does not apply, so these regions should not be interpreted as sensitivity to thermally produced LLPs. The dashed line marks a proper decay time of $0.1$~s, used as an illustrative Big Bang Nucleosynthesis (BBN) benchmark. The sensitivity to specific model parameters can then be inferred from Eq.~\eqref{eq:gamma}. As an example, the blue diagonal lines are constants in the effective coupling strength $c y^2$ for the simple two-body decay case $\Gamma_X = c y^2 m_X$ ($\alpha = 0$). As THEIA is only sensitive to low GW frequencies, c.f., Fig.~\ref{fig:spe}, it can probe small couplings $\sqrt{c}y \lesssim 10^{-11}$ whereas LISA can test $\sqrt{c}y \lesssim 10^{-7.5}$, although this is mainly a consequence of the chosen blue-tilted primordial spectrum with $n_T = 0.3$.

Figures~\ref{fig:generic-parametrization0}, \ref{fig:generic-parametrization24-100} and \ref{fig:generic-parametrization24-1000} present the projected sensitivities of THEIA and LISA in the plane of the effective coupling strength $cy^2$ and the LLP mass $m_X$, adopting the general decay-width parametrization of Eq.~\eqref{eq:gamma}. We consider three representative benchmark scenarios corresponding to different classes of LLP decays: $\alpha = 0$, representative of renormalizable two-body decays such as the $B-L$ gauge boson discussed in Sec.~\ref{sec:frame}; $\alpha=2$, corresponding to decays mediated by dimension-five effective operators; and $\alpha=4$, characteristic of three-body decays mediated by heavy states, such as the HNL benchmark with $m_N < m_W$. For the effective operators, we illustrate two representative new-physics scales, $\Lambda=10^2$ and $10^7$~GeV. The coloured bands correspond to $3\times10^{-3} < \text{SNR}_\text{rel} < 0.9$, indicating a weak IMD regime. As expected from Eq.~\eqref{eq:dilution}, the location of the IMD region follows the scaling $\mathcal{D}\propto m_X/\sqrt{\Gamma_X}$ and is therefore controlled by the mass dependence of the decay width through the parameter $\alpha$. For $\alpha < 1$, maintaining a comparable amount of entropy injection requires a larger effective coupling $cy^2$ as $m_X$ increases, whereas for $\alpha > 1$, the opposite behaviour is observed and smaller couplings become sufficient at larger masses. The kinks visible in the $\alpha = 0$ regions originate from the finite frequency coverage of the detectors. As the characteristic suppression frequency $f_{\rm sup}$ moves outside the detector sensitivity window, the relative distortion of the observable GW spectrum decreases and the sensitivity correspondingly weakens. This transition occurs around $m_X\simeq10$~GeV for THEIA and $m_X \approx 10^7$~GeV for LISA.

\section{Complementarity between GW Observatories and Direct LLP Searches}
\label{sec:model}
The generic parametrization in Eq.~\eqref{eq:gamma} captures the leading dependence of an LLP-induced IMD era on the mass and total decay width. Realistic models, however, contain thresholds, changing branching fractions and possible failures of thermalization. We therefore compare the generic description with exact widths in three benchmark scenarios--a $U(1)_{B-L}$ $Z^\prime$, an HNL and a Higgs-portal singlet scalar--and overlay the corresponding GW reach with direct LLP searches. Throughout this section the GW reach is conditional on the benchmark primordial tensor spectrum used above, unless stated otherwise.

\subsection{$Z^\prime$ Gauge Boson}
An additional $U(1)_{B-L}$ gauge symmetry is a well-motivated extension of the Standard Model and naturally appears in seesaw constructions~\cite{Minkowski:1977sc,Mohapatra:1979ia,Yanagida:1979as,Gell-Mann:1979vob,Mohapatra:1980qe}. We consider a pure $B-L$ gauge boson with negligible kinetic mixing and no decays into right-handed neutrinos; the latter assumption avoids additional model dependence in the lifetime. The relevant interaction is
\begin{align}
    \mathcal{L} \supset
    \frac{1}{2}m_{Z'}^2 Z'_\mu Z'^{\mu}
    + g_{B-L} Z'_\mu \sum_f q_f \bar f\gamma^\mu f,
    \label{eq:LZp}
\end{align}
where $q_q=1/3$ and $q_\ell=-1$. The total width is
\begin{align}
\label{eq:totaldecay_app}
    \Gamma_{Z'}=
    \sum_i\Gamma(Z'\to\ell_i\bar\ell_i)
    +\sum_i\Gamma(Z'\to\nu_i\bar\nu_i)
    +\sum_i\Gamma(Z'\to q_i\bar q_i),
\end{align}
with
\begin{align}
\label{partialdecay_app}
    \Gamma(Z'\to\ell_i\bar\ell_i)
    =2\Gamma(Z'\to\nu_i\bar\nu_i)
    &=3\Gamma(Z'\to q_i\bar q_i)\nonumber\\
    &=\frac{1}{3}\frac{g_{B-L}^2}{4\pi}m_{Z'}
    \left(1+\frac{2m_f^2}{m_{Z'}^2}\right)\sqrt{1-\frac{4m_f^2}{m_{Z'}^2}}.
\end{align}
Away from thresholds, $\Gamma_{Z'}\propto g_{B-L}^2m_{Z'}$, corresponding to $\alpha=0$ in Eq.~\eqref{eq:gamma}.
\begin{figure}[!tp]
    \centering
    \includegraphics[width=0.49\textwidth]{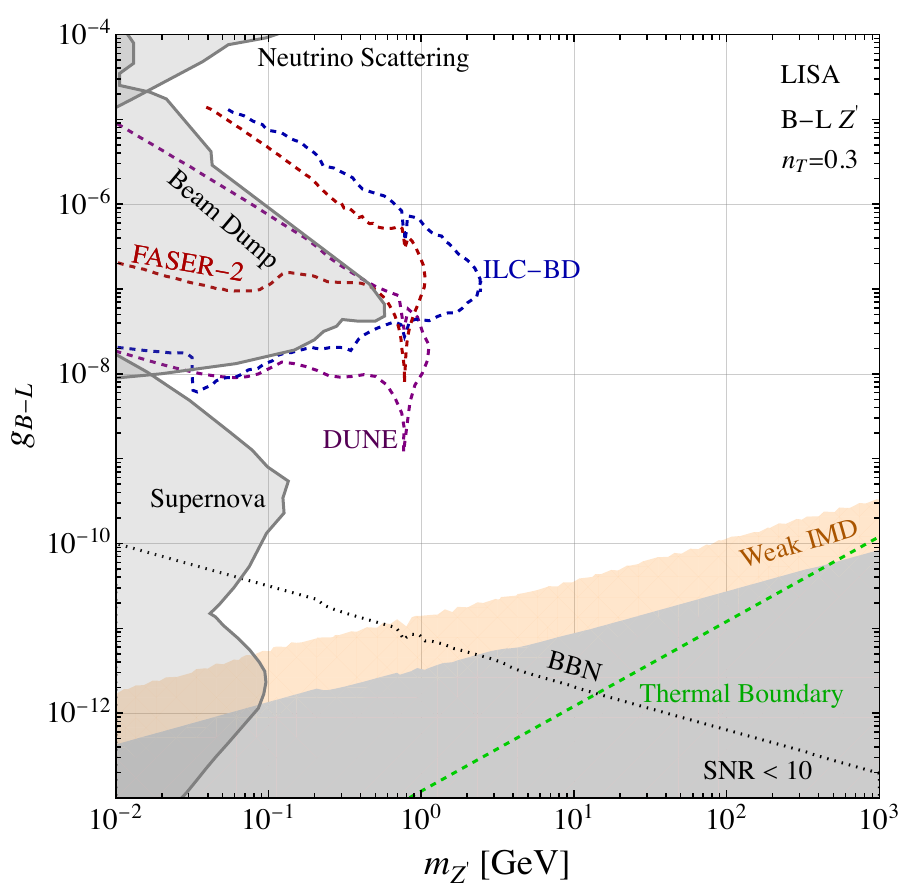}
    \includegraphics[width=0.49\textwidth]{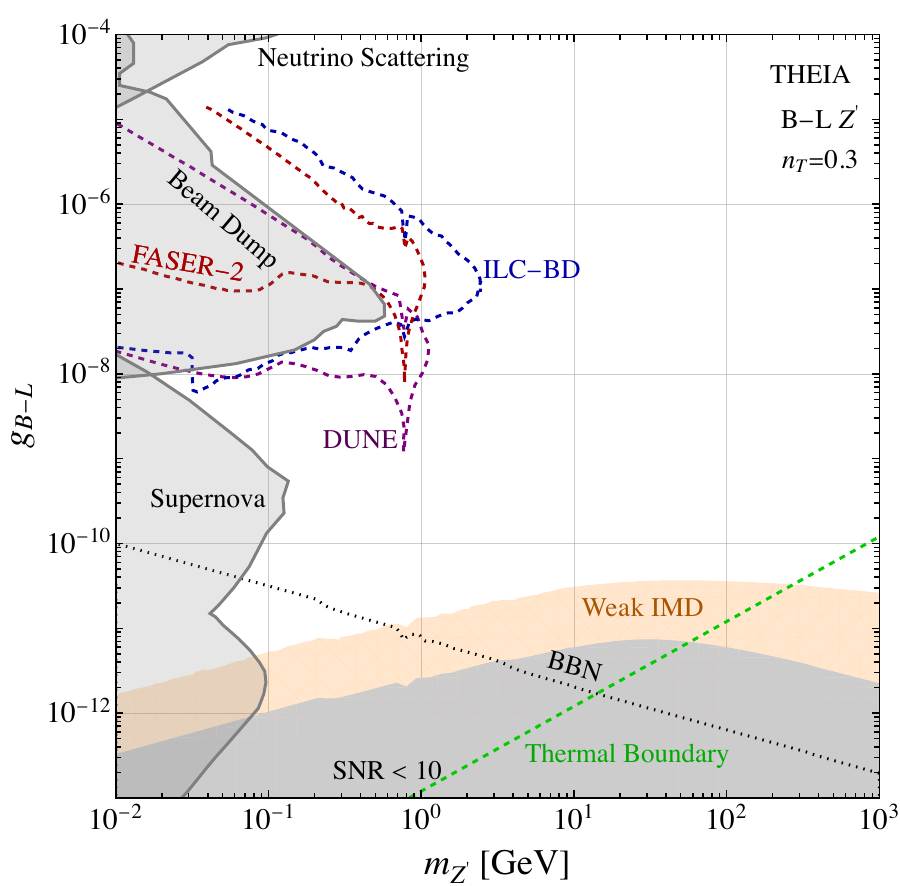}
    \includegraphics[width=0.49\textwidth]{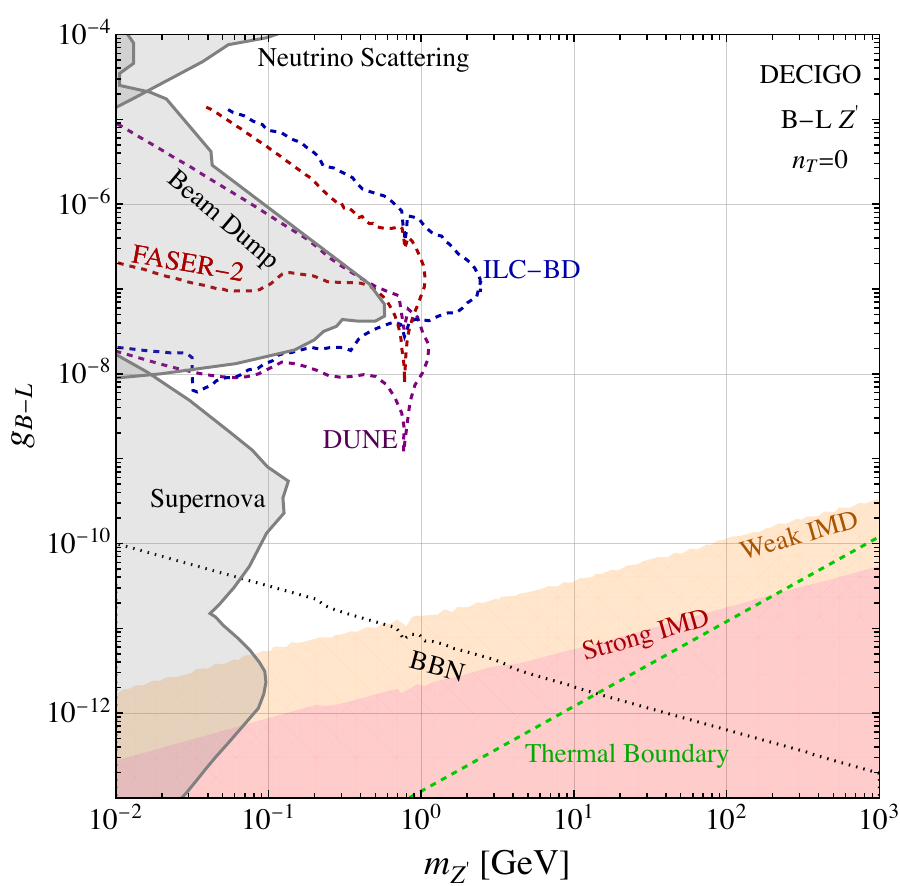}
    \includegraphics[width=0.49\textwidth]{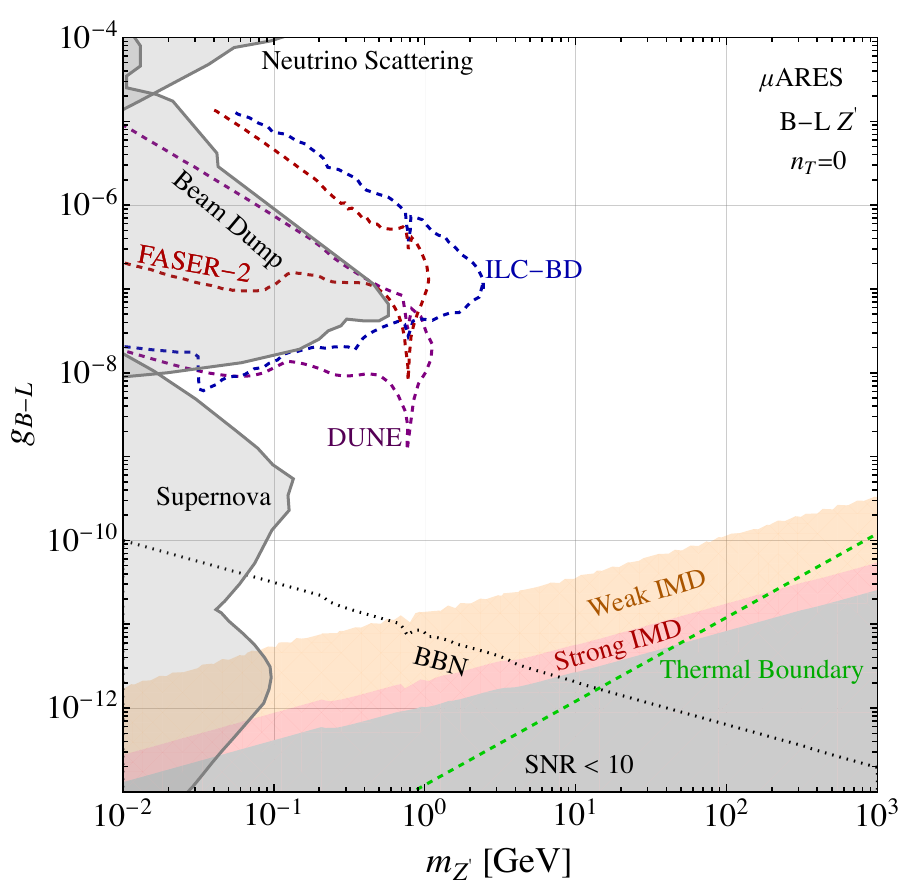}
    \caption{Projected sensitivity of LISA, THEIA, DECIGO and $\mu$ARES to an IMD era induced by a long-lived $B-L$ $Z^\prime$ with mass $m_{Z'}$ and $B-L$ gauge coupling $g_{B-L}$. The $Z^\prime$ abundance assumes one thermal longitudinal degree of freedom. The orange and red regions indicate weak ($3\times10^{-3} < \text{SNR}_\text{rel} < 0.9$) and strong ($\text{SNR}_\text{rel} > 0.9$) IMD, while gray denotes no detectable GWs $\text{SNR}_\text{IMD} < 10$. Existing constraints and future sensitivities of direct searches are overlaid. The dotted black curve marks the illustrative BBN lifetime benchmark $\tau_{Z^\prime}=0.1$~s. The green dashed line labelled ``Thermal Boundary'' indicates where $95\%$ of the assumed thermal abundance is reached for $\phi$ in equilibrium with the SM bath; below it, additional production channels are required.}
\label{fig:zp}
\end{figure}

In the broken $B-L$ phase, we assume that Higgs-portal interactions keep the radial scalar $\phi$ in equilibrium with the SM bath. For $m_\phi\gg m_{Z'}$, decays and inverse decays $\phi\leftrightarrow Z'_L Z'_L$ can thermalize the longitudinal mode~\cite{Seto:2024lik}, which corresponds to the would-be $B-L$ Goldstone mode at high energies. The angle $\vartheta$ denotes the mixing between the SM Higgs and the $B-L$ breaking scalar. For $\phi_0 = \cos\vartheta\,\phi - \sin\vartheta\, h$, the $\phi Z'_\mu Z'_\nu$ vertex is $2i(m_{Z'}^2/v_{B-L})\cos\vartheta\,g_{\mu\nu}$ leading to the decay rate
\begin{equation}
    \Gamma(\phi\to Z'Z')
    = \frac{\cos^2\vartheta\,m_\phi^3}{32\pi v_{B\text{-}L}^2}
    \left(1-4u+12u^2\right)\sqrt{1-4u}
    \;\xrightarrow[\;u\to0\;]{}\;
    \frac{g_{B\text{-}L}^2\cos^2\vartheta\,m_\phi^3}{8\pi\,m_{Z'}^2},
\label{eq:Gphi}
\end{equation}
with $u\equiv m_{Z'}^2/m_\phi^2$ and $m_{Z'}=2g_{B-L}v_{B-L}$. The Boltzmann equations for the $Z'$ evolution can thus be written as
\begin{equation}
    \frac{\mathrm{d}\rho_L}{\mathrm{d}t}+4H\rho_L
    =\langle\Gamma(\phi \rightarrow Z^\prime Z^\prime)\rangle
    \left(\rho_\phi-\rho_\phi^{\rm eq}r^2\right),
\label{eq:sys}
\end{equation}
with $r\equiv\rho_L/\rho_L^{\rm eq}$. With $\rho_\phi=\rho_\phi^{\rm eq}$, the decay and inverse decay drive $r$ toward unity. At fixed $g_\star$, Eq.~\eqref{eq:Gphi} gives $\Gamma(\phi\to Z'_L Z'_L)/H(T=m_\phi)\propto g_{B-L}^2\cos^2\vartheta\,m_\phi M_{\rm Pl}/m_{Z'}^2$. We integrate from $T_{\rm RH}$ and take $m_\phi=T_{\rm RH}$ as a favorable benchmark in the small-mixing limit. Requiring $r_\infty\geq0.95$ then gives
\begin{equation}
    g_{B-L}\;\gtrsim\;1.2\times10^{-13}\left(\frac{m_{Z'}}{\rm GeV}\right)
    \quad\Longleftrightarrow\quad 
    v_{B\text{-}L}\lesssim 4.2\times10^{12}\ \text{GeV},
\label{eq:answer}
\end{equation}
which is shown by the green dashed curve in Fig.~\ref{fig:zp}.
The $f\bar f$ channel alone would need $g_{B-L}\gtrsim10^{-9}$ and is sub-leading. Assuming that the longitudinal mode thermalizes while transverse modes remain unpopulated, we use $g_X=1$ and $Y_{Z'}=45\zeta(3)/(2\pi^4g_{\star S}^{\rm dec})$, with $g_{\star S}^{\rm dec}=106.75$, consistently in both $T_{\rm dom}$ and $\mathcal{D}$ for the $Z'$ results in Figs.~\ref{fig:spe} and~\ref{fig:zp}. The fully populated three-polarization case in Fig.~\ref{fig:blz} is a separate illustrative benchmark.

In Fig.~\ref{fig:zp}, we present the projected sensitivities of LISA, THEIA, DECIGO, and $\mu$ARES to a $Z^\prime$ boson in the mass–coupling plane $(m_{Z^\prime}, g_{B-L})$, expressed in terms of the relative signal-to-noise ratio $\mathrm{SNR}_{\rm rel}$. The blank region corresponds to $\mathrm{SNR}_{\rm rel}<0.003$, where no IMD era occurs. The orange region, defined by $0.003\leq\mathrm{SNR}_{\rm rel}<0.9$, represents the weak IMD regime, while the red region, with $\mathrm{SNR}_{\rm rel}\geq0.9$, represents the strong IMD regime. The gray regions correspond to an absolute signal-to-noise ratio $\mathrm{SNR}_{\rm IMD}<10$, below the detection threshold. Since LISA and THEIA can probe IMD only for $n_T\gtrsim0.3$, we adopt $n_T=0.3$ as their benchmark value. By contrast, DECIGO and $\mu$ARES are already sensitive to IMD for $n_T=0$.

These four detectors can probe a $B-L$ $Z^\prime$ boson with couplings $g_{B-L}\approx10^{-12}$–$10^{-10}$ through the imprints of an IMD era on the GW spectrum. The sensitivity boundaries generally shift toward larger couplings as $m_{Z^\prime}$ increases, reflecting the mass dependence of the dilution factor in Eq.~\eqref{eq:dilutiondecay}, $\mathcal{D}\propto m_X^{1/2}/g_{B-L}$ for $\alpha=0$. As shown in Fig.~\ref{fig:spe}, THEIA probes frequencies around $f\sim10^{-8}$~Hz, substantially lower than those accessible to LISA ($f\sim10^{-2}$~Hz) and the other detectors considered here. At fixed $g_{B-L}$, $T_{\rm dec}\propto\sqrt{\Gamma_{Z'}}\propto m_{Z'}^{1/2}$ grows with the mass, so that for $m_{Z^\prime}\gtrsim10$~GeV the onset frequency $f_{\rm sup}$ of Eq.~\eqref{eq:fsup}, set by $T_{\rm dec}$, moves above THEIA's accessible frequency range, reducing its sensitivity to IMD effects, consistent with the discussion of Figs.~\ref{fig:generic-parametrization0}--\ref{fig:generic-parametrization24-1000}. A smaller $g_{B-L}$, and hence a longer $Z^\prime$ lifetime, is then required to compensate for this loss of sensitivity. This accounts for the turnover in THEIA's sensitivity contours near $m_{Z^\prime}\sim10$~GeV.

The overlaid laboratory and astrophysical constraints and projected sensitivities include those from neutrino scattering, supernovae, beam-dump experiments, DUNE, FASER-2, the ILC beam dump, and collider searches~\cite{Ilten:2018crw, TEXONO:2009knm, Bellini:2011rx, CHARM-II:1993phx, CHARM-II:1994dzw, Lindner:2018kjo, Croon:2020lrf, Shin:2022ulh, Bjorken:2009mm, Banerjee:2019pds, Dev:2021qjj, FASER:2018eoc, Asai:2022zxw}. The dotted black curve marks the illustrative BBN lifetime benchmark $\tau_{Z^\prime}=0.1$~s, rather than a dedicated model-specific exclusion. Supernova constraints are particularly relevant for $m_{Z^\prime}\lesssim0.1$~GeV, whereas most terrestrial searches lose sensitivity below $g_{B-L}\sim10^{-4}$ for $m_{Z^\prime}\gtrsim1$~GeV. GW observations therefore provide access to the parameter region associated with cosmologically long lifetimes, which is difficult to probe directly.

\subsection{Heavy Neutral Lepton}
\begin{figure}[t!]
\centering
\includegraphics[width=0.49\textwidth]{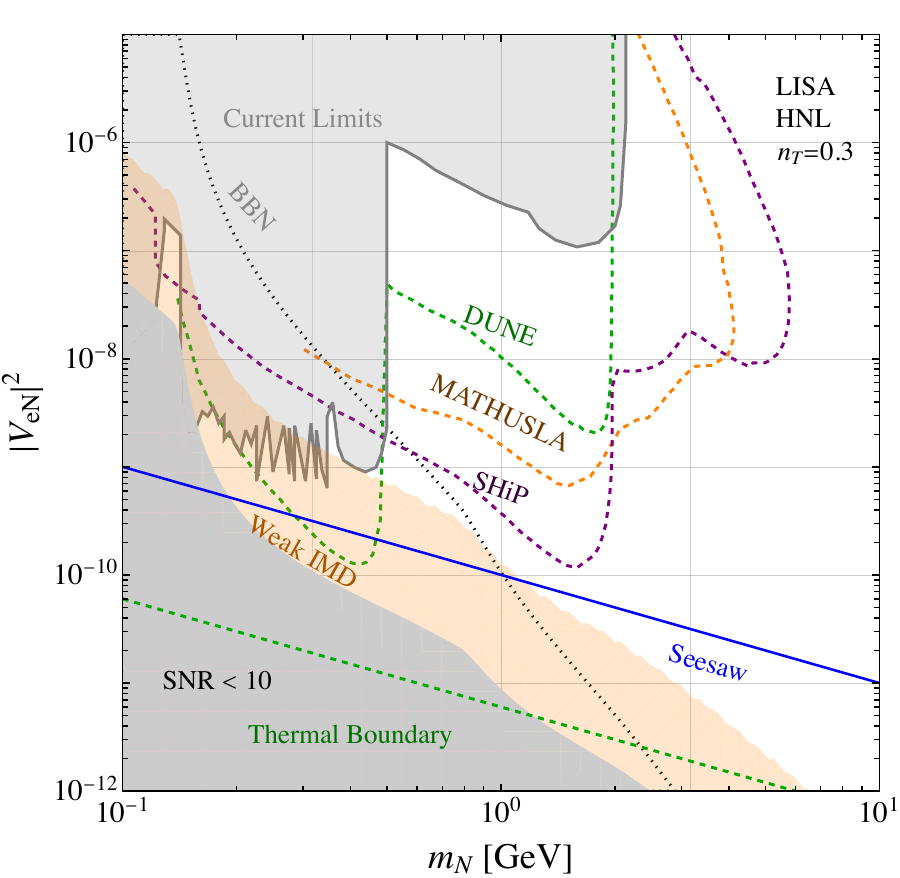}
\includegraphics[width=0.49\textwidth]{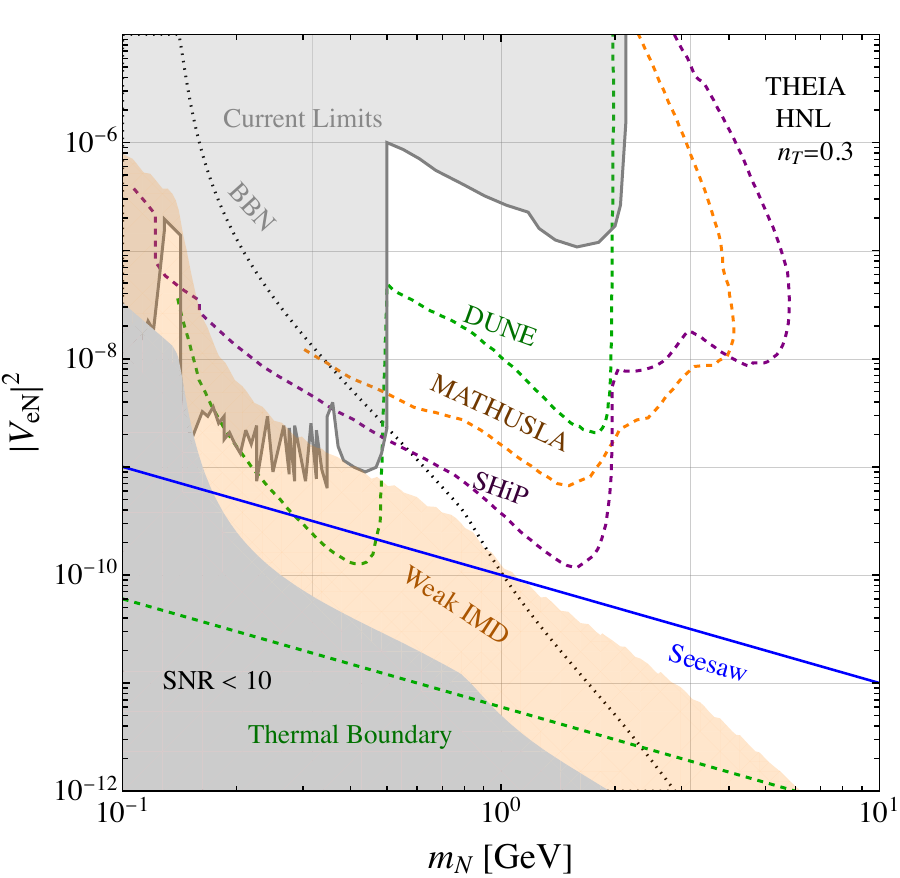}
\includegraphics[width=0.49\textwidth]{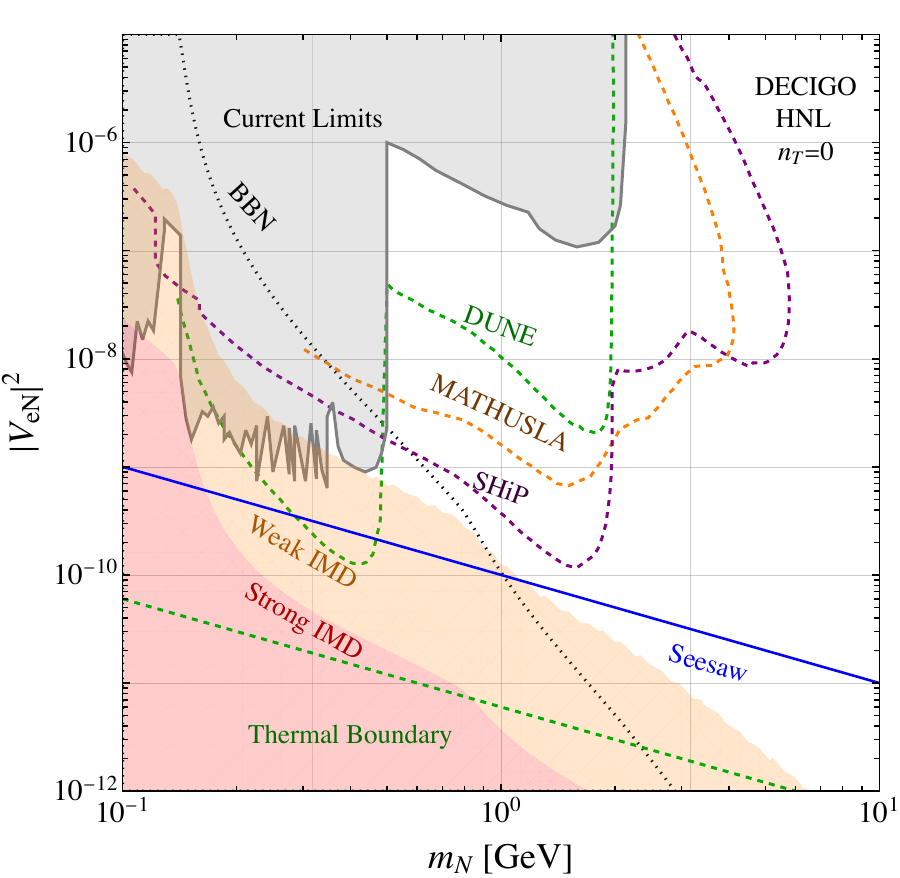}
\includegraphics[width=0.49\textwidth]{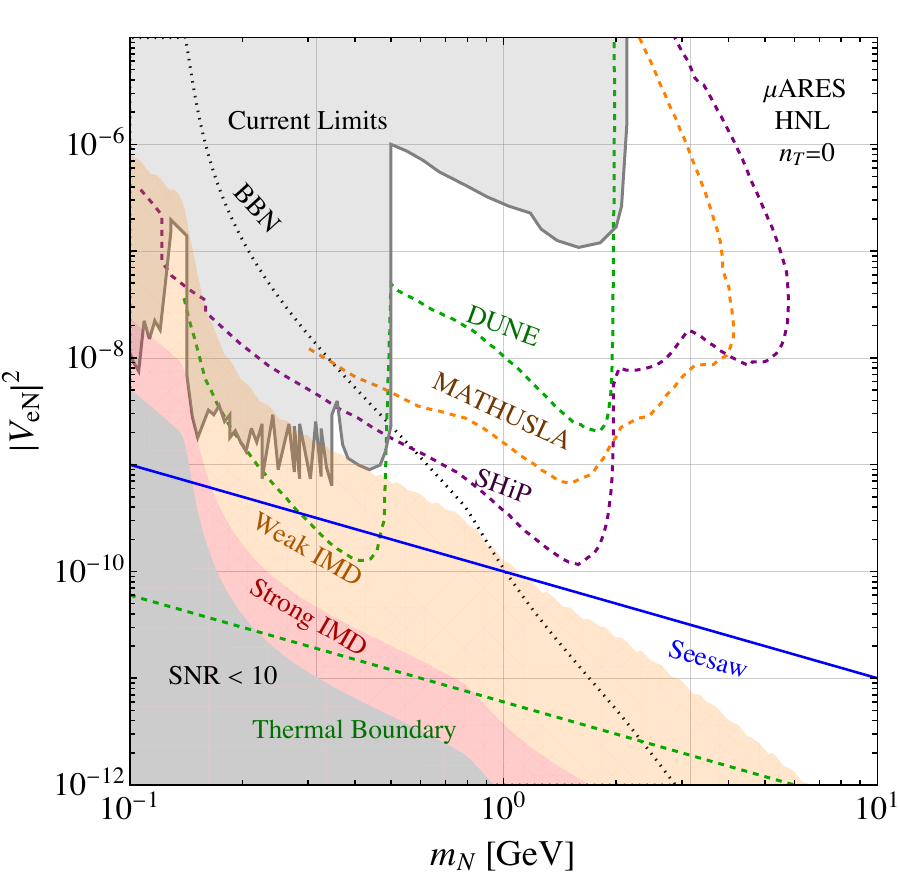}
\caption{Same as Fig.~\ref{fig:zp}, but for an HNL with mass $m_N$ and electron-flavor mixing $|V_{eN}|^2$. The cosmological abundance is that of a single thermally populated Majorana HNL ($g_X=2$). The dotted BBN curve uses $\tau_N=0.02$~s~\cite{Boyarsky:2020dzc}; below the pion threshold it is only an illustrative continuation. The dashed green line is the approximate rate-based thermalization boundary; the blue seesaw line denotes $m_N|V_{eN}|^2 = 0.1$~eV.}
\label{fig:hnl}
\end{figure}

We next consider an HNL that mixes predominantly with the electron flavor, treating its mass $m_N$ and mixing $|V_{eN}|^2$ as independent phenomenological parameters. In contrast to the illustrative benchmark of Fig.~\ref{fig:blz}, which assumes three degenerate Majorana HNLs, the scans in Fig.~\ref{fig:hnl} consider a single Majorana HNL with $g_X=2$. Mixing with the muon or tau flavor leads to similar cosmological signatures but different laboratory constraints. For $m_N\ll m_W$, the decay width approximately follows the three-body scaling $\Gamma_N\propto |V_{eN}|^2m_N^5$, corresponding to $\alpha=4$ in Eq.~\eqref{eq:gamma}. The dilution factor therefore scales as $\mathcal{D}\propto m_N^{-3/2}/|V_{eN}|$ according to Eq.~\eqref{eq:dilutiondecay}. Near hadronic thresholds and above the electroweak threshold, additional decay channels modify this simple scaling. The blue seesaw line in Fig.~\ref{fig:hnl} corresponds to $m_N|V_{eN}|^2 = 0.1$~eV, the approximate light-neutrino mass contribution from a single HNL in the type-I seesaw mechanism~\cite{Borboruah:2025hai}.
Figure~\ref{fig:hnl} shows that GW detectors can probe mixing strengths spanning $|V_{eN}|^2\sim10^{-12}$–$10^{-6}$ over the mass range $m_N\sim0.1$–$10$~GeV, with sensitivity contours that approximately follow the scaling above. Below the thermal boundary, mixing-induced production is too weak to establish the assumed thermal HNL abundance. The thermalization criterion is $\Gamma_{\rm prod}>3H$~\cite{Borboruah:2025hai}, evaluated at the characteristic temperature $T_{\rm max}\approx10~\mathrm{GeV}\,(m_N/1~\mathrm{GeV})^{1/3}$, where HNL production is most efficient after accounting for matter effects~\cite{Syvolap:2021yan}. Forward scattering and collisional damping modify active--sterile mixing in the plasma, so $\Gamma_{\rm prod}$ differs from the vacuum decay width. This yields the approximate lower bound $|V_{eN}|^2\gtrsim6\times10^{-12}(1~\mathrm{GeV}/m_N)$~\cite{Syvolap:2021yan}. Below the boundary, the plotted IMD signal requires an additional source of HNLs.

Existing constraints from peak searches, meson decays, and beam-dump experiments exclude substantial portions of the MeV–GeV parameter space. Constraints from PS191 and NA62, together with the projected sensitivities of SHiP, DUNE, FASER-2, and MATHUSLA, cover complementary regions~\cite{Bolton:2019pcu, Bernardi:1987ek, NA62:2020mcv, NA62:2025csa, Alekhin:2015byh, Curtin:2018mvb, FASER:2018eoc}. For $m_N\gtrsim\mathcal{O}(1)$~GeV, GW observatories can probe mixing strengths below current direct limits, with partial overlap with the projected reach of future LLP facilities. The BBN curve uses $\tau_N=0.02$~s as an approximate benchmark motivated by meson-induced bounds on thermally produced HNLs above the pion threshold~\cite{Boyarsky:2020dzc}.

\subsection{Singlet Scalar}
\label{sec:singlet}
A Higgs-portal singlet scalar is another representative LLP whose decay pattern changes significantly with mass. We use
\begin{align}
    \mathcal{L}\supset
    \frac{1}{2}\mu_S^2\tilde S^2
    -\frac{\lambda_S}{4}\tilde S^4
    -\frac{\lambda_{HS}}{2}\tilde S^2|H|^2,
\end{align}
so that after electroweak symmetry breaking the scalar couples to SM states through the mixing angle $\theta$. Here, $H\supset(v+h_0)/\sqrt2$ and $\tilde S=v_S+s_0$, where $h_0$ and $s_0$ are the fluctuations in the gauge basis, and the mass eigenstates $h$ and $S$ are defined by $h_0 = \cos\theta\,h+\sin\theta\,S$, $s_0=-\sin\theta\,h+\cos\theta\,S$. Throughout, $S$ denotes the light, mostly-singlet mass eigenstate. Its total width is approximated by
\begin{align}
    \Gamma_S\simeq \sin^2\theta\,\Gamma_h(m_S),
\end{align}
with branching fractions taken from Fig.~2 of Ref.~\cite{Gershtein:2020mwi}. For $m_S<2m_\pi$, the tree-level leptonic partial widths are
\[
    \Gamma(S\to\ell^+\ell^-)=
    \frac{\sin^2\theta\,m_S}{8\pi}
    \left(\frac{m_\ell}{v}\right)^2
    \left(1-\frac{4m_\ell^2}{m_S^2}\right)^{3/2}
\]
for $m_S>2m_\ell$, with color factor $N_c=1$. Away from the lepton thresholds, these decays behave as an effective $\alpha=0$ case. Around the hadronic threshold, mesonic modes dominate,
\begin{align}
\label{eq:scalar_partial_widths}
    \Gamma(S\to\pi\pi)&\simeq
    \frac{3\sin^2\theta\,m_S^3}{32\pi v^2}
    \left(\frac{2}{9}+\frac{11m_\pi^2}{9m_S^2}\right)^2
    \left(1-\frac{4m_\pi^2}{m_S^2}\right)^{1/2},\nonumber\\
    \Gamma(S\to K\bar K)&=
    \frac{\sin^2\theta}{8\pi v^2m_S}
    \left|F_K(m_S^2)\right|^2
    \left(1-\frac{4m_K^2}{m_S^2}\right)^{1/2},
\end{align}
The leading-order chiral scaling corresponds approximately to $\alpha=2$~\cite{Fradette:2017sdd,Okada:2019opp,Datta:2025yow}. The pion-pair expression is the leading-order chiral result summed over $\pi^+\pi^-$ and $\pi^0\pi^0$~\cite{Winkler:2018qyg}. The kaon-pair expression includes $K^+K^-$ and $K^0\bar K^0$, with $F_K(s)=[7\Gamma_K(s)+7\Delta_K(s)+2\Theta_K(s)]/9$ in terms of the scalar form factors defined in Ref.~\cite{Winkler:2018qyg}. For $m_S\gtrsim2m_b$, fermionic decays again dominate but with a larger effective coefficient because of the bottom Yukawa coupling and additional channels.

\begin{figure}[t!]
\centering
\includegraphics[width=0.49\textwidth]{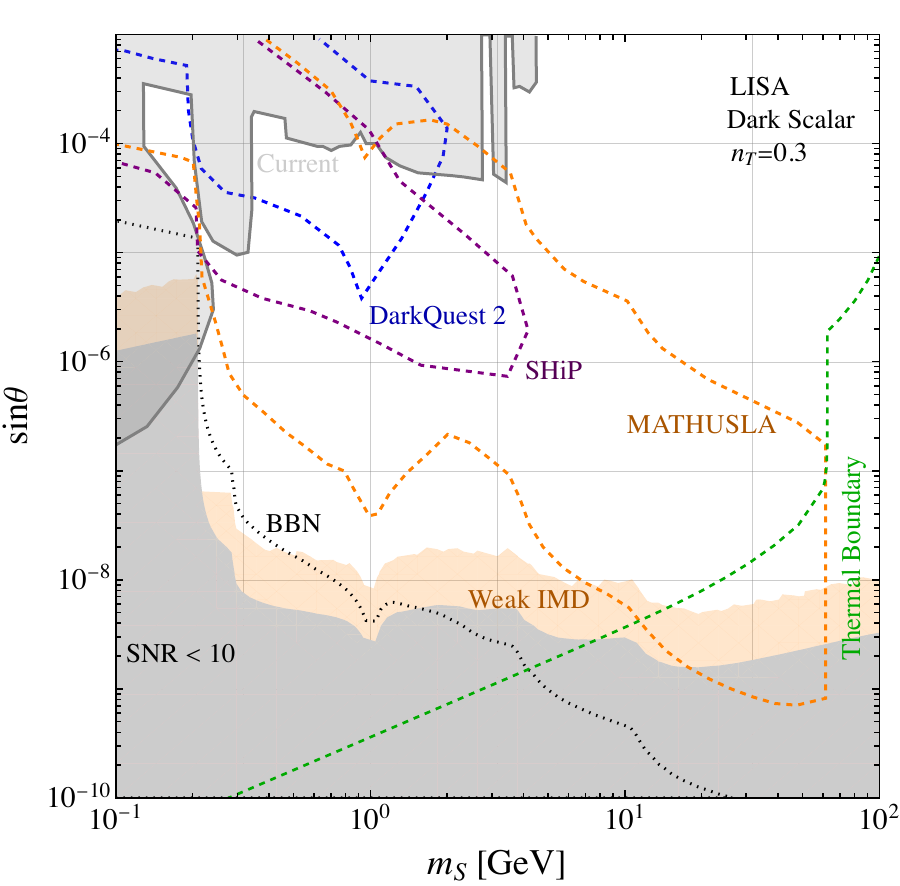}
\includegraphics[width=0.49\textwidth]{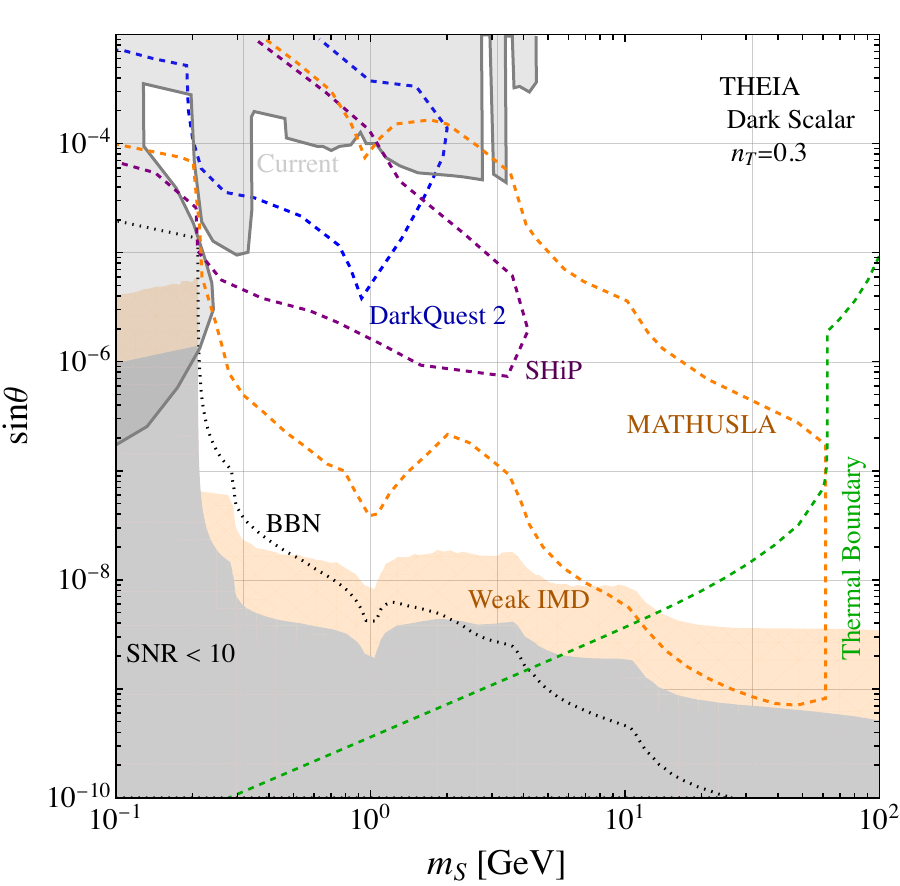}
\includegraphics[width=0.49\textwidth]{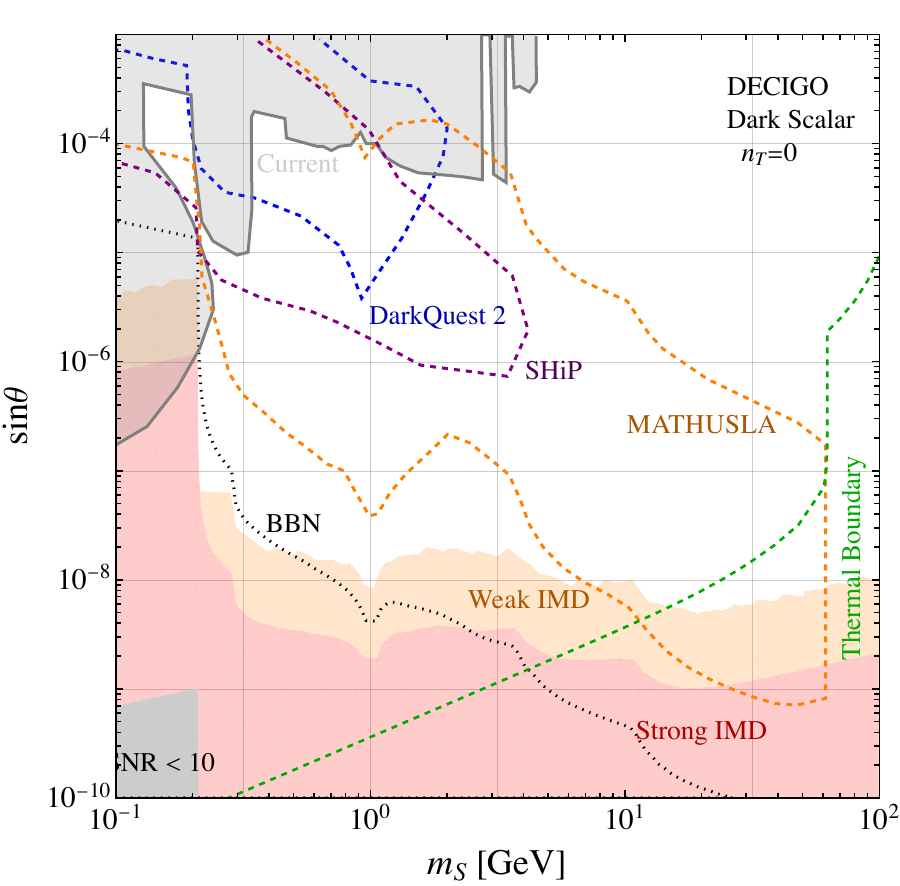}
\includegraphics[width=0.49\textwidth]{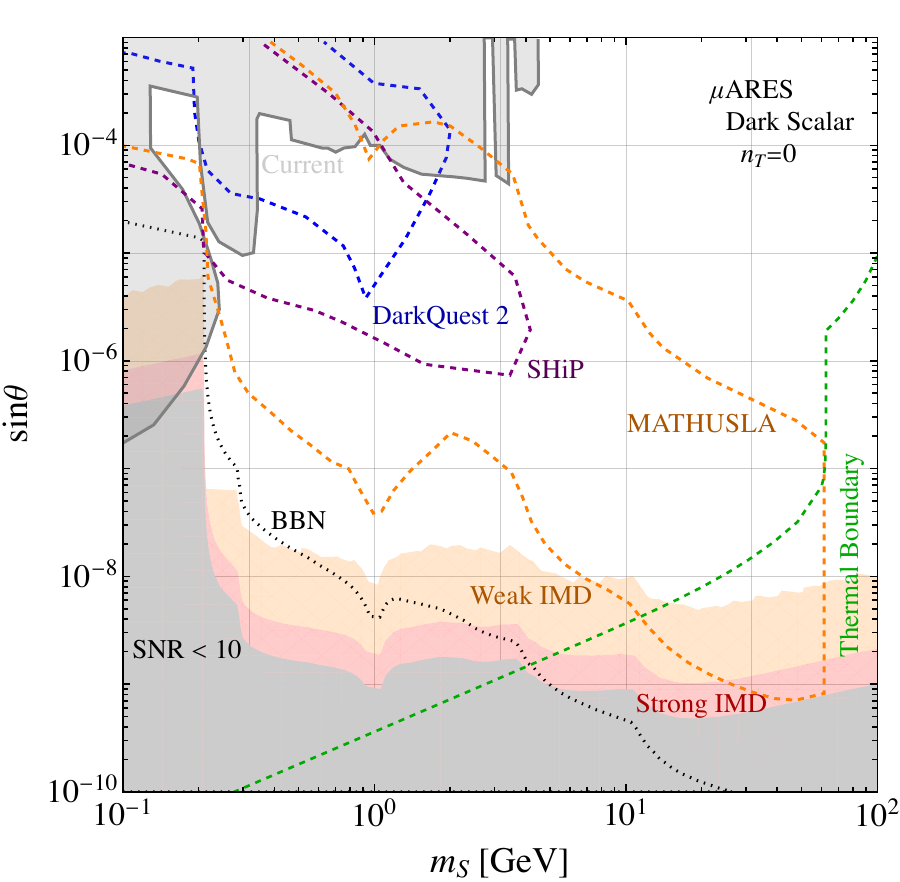}
\caption{Same as Fig.~\ref{fig:zp}, but for a Higgs-portal singlet scalar with mass $m_S$ and mixing parameter $\sin\theta$. The dotted BBN curve marks the illustrative lifetime benchmark $\tau_S=0.1$~s. The green dashed line denotes the $95\%$ thermal-abundance boundary for $\lambda_S\leq1$ in the benchmark described below.}
\label{fig:singlet}
\end{figure}

Figure~\ref{fig:singlet} shows that GW detectors can probe mixing strengths spanning $\sin\theta\sim10^{-9}$–$10^{-5}$ over the mass range $m_S\sim10^{-1}$–$10^2$~GeV. The mass dependence of the sensitivity is more intricate in this case because the dominant decay channels change across the relevant mass range. In the light-fermion regime, $\mathcal{D}\propto\sqrt{m_S}/\sin\theta$, so heavier scalars produce stronger dilution at fixed mixing. In the mesonic regime, the approximate scaling $\Gamma_S\propto\sin^2\theta\,m_S^3/v^2$ instead gives $\mathcal{D}\propto1/(\sin\theta\sqrt{m_S})$, reversing the mass dependence.

The green dashed curves represent the thermal boundary. For $m_S < m_h/2$, thermalization can proceed through $h\leftrightarrow SS$. In the small-mixing limit with $m_h^2\sin^2\theta\ll m_S^2$, the width is approximately~\cite{Robens:2015gla}
\begin{equation}
    \Gamma(h\to SS)\simeq
    \frac{\lambda_S\sin^2\theta\,(m_h^2+2m_S^2)^2}
    {16\pi m_hm_S^2}
    \sqrt{1-\frac{4m_S^2}{m_h^2}}.
\end{equation}
Above this threshold, $hh\leftrightarrow SS$ and mixing-induced decays and inverse decays involving SM particles remain available, but generally require larger mixing. We solve the Boltzmann equation, requiring $n_S/n_S^{\rm eq}=0.95$ at $T=m_S$ from zero initial abundance at $T_i=120$~GeV, and take $\lambda_S=1$ to maximize $\Gamma(h \rightarrow S S)$. We use vacuum masses and couplings and assume both symmetries remain broken in this interval. The rise near $m_S=m_h/2$ reflects the closure of $h\to SS$.

Existing constraints from rare meson decays, beam-dump experiments, exotic Higgs decays, and direct scalar searches exclude portions of this parameter space, while DarkQuest, SHiP, and MATHUSLA offer complementary future sensitivity~\cite{Datta:2025yow,Curtin:2018mvb}. The projected GW reach overlaps with that of these future LLP searches, particularly for $m_S\gtrsim10$~GeV, potentially enabling a cross-check of an IMD interpretation of the observed GW spectrum.

\section{Discussion and Conclusion}
\label{sec:con}
Inflationary gravitational waves offer a uniquely sensitive probe of heavy, weakly coupled particles that can modify the expansion history of the Universe before BBN \cite{Dasgupta:2022isg, Bhaumik:2022pil, Barman:2022yos, Ghoshal:2022jdt, Dunsky:2021tih, Bernal:2020ywq, Ghoshal:2020vud}; see also Refs.~\cite{Seto:2003kc, Boyle:2007zx, Nakayama:2008wy, Kuroyanagi:2014nba, Cui:2018rwi, DEramo:2019tit, Gouttenoire:2019rtn, Allahverdi:2020bys}. In this work we have analyzed a generic class of scenarios in which a thermally produced long-lived particle temporarily dominates the energy density, generates an intermediate matter-dominated era, and subsequently reheats the thermal bath through its decay. The resulting entropy injection suppresses the inflationary GW background above a characteristic frequency, producing a feature whose location, depth, and width can be related to the LLP mass and decay rate.

Our main contribution has been to organize this physics in a way that is useful both conceptually and phenomenologically. We introduced a generic decay-width parametrization, mapped it onto detector-level GW observables, and then tested it against exact calculations in three representative models: a gauged $Z^\prime$, an HNL, and a singlet scalar. This makes it possible to separate what is generic from what is model specific. The existence of an IMD-induced suppression feature, and its parametric scaling with $(m_X,\Gamma_X)$, are robust consequences of the cosmological history. By contrast, the detailed conversion of that feature into underlying couplings such as $g_{B-L}$, $|V_{eN}|^2$, or $\sin\theta$ depends on decay thresholds, branching fractions, thermalization, and the assumed inflationary inputs.

We have also clarified the interpretation of the detector reach. The region classification based on $\text{SNR}_\text{rel}$ is an operational way to distinguish negligible, moderate and strong IMD distortions, while the additional requirement $\text{SNR}_\text{IMD} > 10$ determines whether the suppressed spectrum is actually observable. Within this framework, DECIGO is most sensitive to high-frequency features, $\mu$ARES and LISA probe an intermediate range, and THEIA is particularly sensitive to low-frequency distortions but loses reach once the IMD-induced dip moves outside its frequency band. This frequency dependence explains the turning points visible in the generic and model-specific sensitivity curves.

Several limitations of the present treatment should be kept in mind. First, the detector reach is conditional on the assumed primordial tensor spectrum, especially the blue tilt, tensor-to-scalar ratio and inflaton reheating temperature. Second, the generic decay-width parametrization captures the leading mass and coupling scaling, but exact thresholds, branching fractions, hadronic uncertainties and hidden-sector cascade decays require model-specific input. Third, the main analysis assumes an initially thermal LLP abundance and rapid thermalization of the decay products; regions where these assumptions fail are either excluded or indicated separately. Finally, BBN, $\Delta N_\text{eff}$ and laboratory limits can shift in nonminimal realizations, so the complementarity plots should be interpreted as benchmark comparisons rather than fully model-independent exclusions.

Finally, our results emphasize the complementarity between GW observatories and laboratory LLP searches. For all three benchmark scenarios there exist regions in which future facilities such as DUNE, SHiP, and MATHUSLA overlap with GW sensitivity, allowing for cross-validation of a potential signal. At the same time, GW observatories can probe cosmologically long lifetimes and very small couplings that are difficult to reach directly on Earth. In this sense, primordial GWs do not merely provide another search channel; they probe a distinct physical aspect of LLPs, namely their impact on the thermal history of the early Universe. That complementarity is the central message of this work.

\acknowledgments
W. L. is supported by "the Fundamental Research Funds for the Central Universities" No.30926010213, the State Key Laboratory of Dark Matter Physics, and the Stability Support Program for Basic Research (Grant No.WZJC20260210). F.~F.~D. acknowledges support from the UK Science and Technology Facilities Council (STFC) via the Consolidated Grants ST/P00072X/1 and ST/T000880/1. A.~G. acknowledges support from the Royal Society, UK, funding reference: NIF\ R1\ 253963 and he thanks Deep Ghosh, Pankaj Borah and Angus Spalding for useful discussions.

\bibliography{ref}
\end{document}